\documentclass[11pt,english,onecolumn]{IEEEtran}
\usepackage[T3,T1]{fontenc}
\usepackage[utf8]{inputenc}
\usepackage{babel}
\usepackage{mathtools}
\usepackage{needspace}

\usepackage[mathscr]{eucal}
\usepackage{epsfig,epsf,psfrag}
\usepackage{amssymb,amsmath,amsthm,latexsym}
\usepackage{amsmath,graphicx,xcolor,url}
\usepackage[caption=false]{subfig} 
\usepackage{fixltx2e}
\usepackage{array}
\usepackage{verbatim}
\usepackage{bm}
\usepackage{algorithmic}
\usepackage{algorithm}
\usepackage{verbatim}
\usepackage{textcomp}
\usepackage{mathrsfs,overpic}
\usepackage{epstopdf}
\usepackage{amsfonts}
\usepackage[numbers]{natbib}
\mathtoolsset{showonlyrefs} 

\usepackage{tikz}
\usepackage{float}
\usepackage{tabularx}
\usepackage{multirow}
\usetikzlibrary{patterns}

\def\1{\mathbf{1}}

\catcode`~=11 \def\UrlSpecials{\do\~{\kern -.15em\lower .7ex\hbox{~}\kern .04em}} \catcode`~=13 

\allowdisplaybreaks[1]

\DeclareMathAlphabet{\mathbsf}{OT1}{cmss}{bx}{n}
\DeclareMathAlphabet{\mathssf}{OT1}{cmss}{m}{sl}

\DeclareSymbolFont{bsfletters}{OT1}{cmss}{bx}{n}  
\DeclareSymbolFont{ssfletters}{OT1}{cmss}{m}{n}
\DeclareMathSymbol{\bsfGamma}{0}{bsfletters}{'000}
\DeclareMathSymbol{\ssfGamma}{0}{ssfletters}{'000}
\DeclareMathSymbol{\bsfDelta}{0}{bsfletters}{'001}
\DeclareMathSymbol{\ssfDelta}{0}{ssfletters}{'001}
\DeclareMathSymbol{\bsfTheta}{0}{bsfletters}{'002}
\DeclareMathSymbol{\ssfTheta}{0}{ssfletters}{'002}
\DeclareMathSymbol{\bsfLambda}{0}{bsfletters}{'003}
\DeclareMathSymbol{\ssfLambda}{0}{ssfletters}{'003}
\DeclareMathSymbol{\bsfXi}{0}{bsfletters}{'004}
\DeclareMathSymbol{\ssfXi}{0}{ssfletters}{'004}
\DeclareMathSymbol{\bsfPi}{0}{bsfletters}{'005}
\DeclareMathSymbol{\ssfPi}{0}{ssfletters}{'005}
\DeclareMathSymbol{\bsfSigma}{0}{bsfletters}{'006}
\DeclareMathSymbol{\ssfSigma}{0}{ssfletters}{'006}
\DeclareMathSymbol{\bsfUpsilon}{0}{bsfletters}{'007}
\DeclareMathSymbol{\ssfUpsilon}{0}{ssfletters}{'007}
\DeclareMathSymbol{\bsfPhi}{0}{bsfletters}{'010}
\DeclareMathSymbol{\ssfPhi}{0}{ssfletters}{'010}
\DeclareMathSymbol{\bsfPsi}{0}{bsfletters}{'011}
\DeclareMathSymbol{\ssfPsi}{0}{ssfletters}{'011}
\DeclareMathSymbol{\bsfOmega}{0}{bsfletters}{'012}
\DeclareMathSymbol{\ssfOmega}{0}{ssfletters}{'012}

\DeclareMathOperator{\supp}{supp}

\DeclareMathOperator{\Vol}{Vol}

\newtheorem{theorem}{Theorem} 
\newtheorem{lemma}[theorem]{Lemma}

\newtheorem{corollary}[theorem]{Corollary}

\newtheorem{remark}{Remark}

\newcommand{\qednew}{\nobreak \ifvmode \relax \else
      \ifdim\lastskip<1.5em \hskip-\lastskip
      \hskip1.5em plus0em minus0.5em \fi \nobreak
      \vrule height0.75em width0.5em depth0.25em\fi}

\usepackage{bm,bbm}

\usepackage[unicode=true,pdfusetitle,
 bookmarks=true,bookmarksnumbered=true,bookmarksopen=true,bookmarksopenlevel=3,
 breaklinks=false,pdfborder={0 0 1},backref=false,colorlinks=true]{hyperref}
\hypersetup{
 pdfpagelayout=OneColumn,pdfnewwindow=true,pdfstartview=XYZ,plainpages=false,
 linkcolor=blue,urlcolor=blue,citecolor=red,anchorcolor=blue}

\usepackage{lineno}

\newcommand{\dd}{\,\mathrm{d}}
\newcommand{\norm}[1]{\left\lVert #1\right\rVert_2}
\newcommand{\Nr}{N_r}
\newcommand{\GammaDist}{\operatorname{Gamma}}
\newcommand{\Normal}{\mathcal{N}}

\begin{document}
\title{Dimension-Uniform Sharpness in R\'enyi Entropy Power Inequalities}
\author{Hao Wu and Yonglong Li\thanks{H. Wu and Y. Li are with the School of Mathematics and Statistics, Xi'an Jiaotong University, Xi'an 710049, China 
(e-mails: haowu@mail.nankai.edu.cn and liyonglong@xjtu.edu.cn). The work of H. Wu was supported by the China Postdoctoral Science Foundation under grant 2026M793399.
}}
\maketitle
\begin{abstract}
We establish the dimension-uniform sharpness of two forms of the R\'enyi entropy power inequality.
For R\'enyi orders $1<r<\infty$, we construct asymptotically extremizing sequences using uniform densities on Euclidean balls of suitable radii.
For $0<r<1$, we use radial exponential densities to establish sharpness for inputs with full-dimensional log-concave densities.
In both R\'enyi order regions, neither of the two forms of the R\'enyi entropy power inequality admits equality in any finite dimension, and the constructions above approach equality as the dimension grows.
\end{abstract}

\section{Introduction}\label{sec:introduction}

The entropy power inequality (EPI) bounds the entropy of a sum in terms of the entropies of its independent summands. For a random vector $X\in\mathbb{R}^n$ with density $f$, its Shannon differential entropy $h_1(X)$ and entropy power $N_1(X)$ are defined by
\[
 h_1(X)=-\int_{\mathbb{R}^n}f(x)\log f(x)\,dx,
 \qquad N_1(X)=e^{2h_1(X)/n}.
\]
For independent $X,Y$ with Lebesgue densities, finite differential entropies, and finite covariance matrices, the classical Shannon--Stam EPI states that
\begin{equation}\label{eq:intro-shannon-epi}
 N_1(X+Y)\ge N_1(X)+N_1(Y).
\end{equation}
Its equality cases are completely characterized: equality holds if and only if
\begin{equation}\label{eq:intro-shannon-equality}
 X\sim\Normal(\mu_X,\Sigma),\qquad
 Y\sim\Normal(\mu_Y,c\Sigma),\qquad \Sigma\succ0,\quad c>0,
\end{equation}
with arbitrary means $\mu_X,\mu_Y$. Thus Gaussian inputs with proportional covariance matrices attain the sharp bound. The inequality originates in Shannon's work~\cite{Shannon48}, with a rigorous proof by Stam~\cite{stam1959some}; Dembo, Cover, and Thomas~\cite{dembo1991information} develop its connections with convolution and geometric inequalities.
For a comprehensive survey of the proofs of the EPI and a discussion of its applications in information theory, refer to Rioul~\cite{rioul2011information}.

To study the same question for other entropy functionals, consider the R\'enyi family~\cite{Renyi1961OnMO}. For an order $r\in(0,1)\cup(1,\infty)$, the differential R\'enyi entropy $h_r(X)$ and entropy power $N_r(X)$ are defined by
\begin{align}
 h_r(X)&=\frac{1}{1-r}\log\int_{\mathbb{R}^n}f(x)^r\,dx,\nonumber\\
 N_r(X)&=\exp\{2h_r(X)/n\}
 =\left(\int_{\mathbb{R}^n}f(x)^r\,dx\right)^{2/[n(1-r)]}.
 \label{eq:shared-definition}
\end{align}
All logarithms are natural. When $h_r(X)$ is finite for orders in a neighborhood of $1$, the R\'enyi quantities extend continuously to their Shannon counterparts: $h_r(X)\to h_1(X)$ and $N_r(X)\to N_1(X)$ as $r\to1$. The usual normalization factor $(2\pi e)^{-1}$ makes Shannon entropy power equal to $\sigma^2$ for $X\sim\Normal(0,\sigma^2I_n)$. We omit this factor from both $N_1$ and $N_r$, since a common factor cancels in the inequalities below. Translation leaves $N_r$ unchanged, and scalar dilation gives $N_r(aX)=a^2N_r(X)$ for every $a\ne0$.

The direct analogue of \eqref{eq:intro-shannon-epi} with $N_r$ fails in general for $r\ne1$: Bobkov and Marsiglietti~\cite{bobkov2017variants} established this for $r>1$, and Li, Marsiglietti, and Melbourne~\cite{li2020further} for $0<r<1$. Wu and Yu~\cite[Proposition~2]{wu2026entropic} give an alternative proof. This motivates two modifications, with an exponent $\beta$ or a coefficient $C$:
\begin{align}
 N_r(X_1+\cdots+X_k)^\beta
 &\ge \sum_{i=1}^kN_r(X_i)^\beta,
 &&\beta>0,
 \label{eq:intro-power-form}\\
 N_r(X_1+\cdots+X_k)
 &\ge C\sum_{i=1}^kN_r(X_i),
 &&C>0.
 \label{eq:intro-coefficient-form}
\end{align}
Here $X_1,\ldots,X_k$ are independent random vectors in $\mathbb{R}^n$, and $k\ge2$ is the number of summands. We assume that each input $X_i$ has positive, finite entropy power. For $r>1$, no log-concavity assumption is imposed. For the general-input results with $0<r<1$, the inputs have full-dimensional log-concave densities. Both inequalities are R\'enyi EPIs. We call \eqref{eq:intro-power-form} the \emph{power form} and \eqref{eq:intro-coefficient-form} the \emph{coefficient form}. The central question is to determine the smallest exponent $\beta$ for which \eqref{eq:intro-power-form} holds and the largest linear coefficient $C$ for which \eqref{eq:intro-coefficient-form} holds.

For the power form \eqref{eq:intro-power-form} with $1<r<\infty$, Bobkov and Marsiglietti~\cite{bobkov2017variants} proved the case $k=2$ with exponent $\beta=(r+1)/2$ in every dimension. Li~\cite{Li2018rényientropypower} subsequently improved the sufficient exponent from $(r+1)/2$ to $\alpha(r)$, given below, using the sharp Young convolution inequality~\cite{beckner1975inequalities,brascamp1976best}.

For the power form \eqref{eq:intro-power-form} with $0<r<1$, Marsiglietti and Melbourne~\cite{marsiglietti2019entropy} established the case $k=2$ with exponent $\beta=\alpha(r)$ for log-concave inputs in every dimension by combining the reverse Young inequality~\cite{brascamp1976best} with the entropy comparison of Fradelizi, Madiman, and Wang~\cite{fradelizi2016optimal}. In our notation, the sufficient exponents for $r\in(0,1)$ and $r\in(1,\infty)$ are
\begin{equation}\label{eq:intro-known-exponents}
 \alpha(r)=
 \begin{cases}
 \displaystyle\frac{(r-1)\log2}
 {(r+1)\log(r+1)-r\log r-2\log2},&r>1,\\[9pt]
 \displaystyle\frac{(1-r)\log2}
 {(1+r)\log(1+r)-r\log(4r)},&0<r<1.
 \end{cases}
\end{equation}
In both ranges, iteration gives \eqref{eq:intro-power-form} for every finite $k\ge2$ and every $\beta\ge\alpha(r)$; for $0<r<1$, this uses the preservation of log-concavity under convolution. Rioul~\cite{rioul2018renyi} also derives the multi-input power inequality \eqref{eq:intro-power-form} at $\beta=\alpha(r)$ in both order ranges using transport and rotation.

For each fixed $k\ge2$, the coefficient form \eqref{eq:intro-coefficient-form} holds in every dimension with $C=C(r,k)$. Ram and Sason~\cite{ram2016renyi} obtained this coefficient for $1<r<\infty$, and Marsiglietti and Melbourne~\cite{marsiglietti2019entropy} obtained it for full-dimensional log-concave inputs when $0<r<1$. Writing $r'=r/(r-1)$, we have
\begin{equation}\label{eq:intro-fixed-count-coefficient}
 C(r,k)=
 \begin{cases}
 \displaystyle r^{1/(r-1)}
 \left(1-\frac{1}{kr'}\right)^{kr'-1}, & 1<r<\infty,\\[8pt]
 \displaystyle r^{1/(1-r)}
 \left(1+\frac{1-r}{kr}\right)^{1+kr/(1-r)}, & 0<r<1.
 \end{cases}
\end{equation}
For $1<r<\infty$, Bobkov and Chistyakov~\cite{bobkov2015entropypower} proved the coefficient form \eqref{eq:intro-coefficient-form} with $C=C(r)$, given below, for independent inputs in every dimension and every finite $k\ge2$. For $0<r<1$, Marsiglietti and Melbourne~\cite[Proposition~14]{marsiglietti2019entropy} established \eqref{eq:intro-coefficient-form} with $C=C(r)$ for full-dimensional log-concave inputs, again in every dimension and every finite $k\ge2$. In each case, this sufficient coefficient is also obtained by taking the infimum of $C(r,k)$ over $k$:
\begin{equation}\label{eq:intro-all-count-coefficient}
 C(r)=\inf_{k\ge2}C(r,k)=
 \begin{cases}
 \displaystyle\frac{r^{1/(r-1)}}{e}, & 1<r<\infty,\\[7pt]
 \displaystyle e\,r^{1/(1-r)}, & 0<r<1.
 \end{cases}
\end{equation}

To the best of our knowledge, no previous work has established the sharpness of the exponent and coefficients in \eqref{eq:intro-known-exponents}--\eqref{eq:intro-all-count-coefficient} across both order ranges when \eqref{eq:intro-power-form} and \eqref{eq:intro-coefficient-form} are required to hold in every dimension.
For $1<r<\infty$ and each fixed $k\ge2$, an online research note~\cite{renyiSharpOnline2026} uses uniform distributions on high-dimensional Euclidean balls to argue that $C(r,k)$ in \eqref{eq:intro-fixed-count-coefficient} is sharp. We prove that, under the respective input assumptions, $\alpha(r)$ in \eqref{eq:intro-known-exponents} is the smallest exponent in the power form \eqref{eq:intro-power-form} for each fixed $k\ge2$. In the coefficient form \eqref{eq:intro-coefficient-form}, $C(r,k)$ in \eqref{eq:intro-fixed-count-coefficient} is the largest coefficient for fixed $k$, and $C(r)$ in \eqref{eq:intro-all-count-coefficient} is the largest coefficient valid for all finite $k\ge2$.

At $r=0$, the Brunn--Minkowski inequality gives the sharp exponent $\beta=1/2$ in the power form \eqref{eq:intro-power-form} and the sharp coefficient $C=1$ in the coefficient form \eqref{eq:intro-coefficient-form} for independent inputs with full-dimensional log-concave densities and each $k\ge2$. At $r=1$, the iterated Shannon EPI \eqref{eq:intro-shannon-epi} gives both \eqref{eq:intro-power-form} with $\beta=1$ and \eqref{eq:intro-coefficient-form} with $C=1$, and Gaussian inputs show that both values are sharp. At $r=\infty$, Ram and Sason~\cite{ram2016renyi} proved \eqref{eq:intro-coefficient-form} with $C=(1-1/k)^{k-1}$ for independent inputs with bounded densities. We use uniform balls to show that this coefficient is sharp for each fixed $k$, giving the sharp coefficient $1/e$ over all $k\ge2$. Uniform cubes show that \eqref{eq:intro-power-form} fails for every finite $\beta>0$.

The question of \emph{attainment} for $r\in(0,1)\cup(1,\infty)$ is whether some admissible inputs in a finite dimension give equality in the power form \eqref{eq:intro-power-form} at $\beta=\alpha(r)$ or in the coefficient form \eqref{eq:intro-coefficient-form} at $C=C(r,k)$. For $1<r<\infty$, Ram and Sason~\cite[Remark~2]{ram2016renyi} and Rioul~\cite[Remark~5]{rioul2018renyi} noted that, in the proof of the coefficient form \eqref{eq:intro-coefficient-form} at $C=C(r,k)$, the Gaussian equality cases in Young's inequality are incompatible with the uniform-density equality cases in the entropy comparison. The same obstruction applies to Li's proof~\cite{Li2018rényientropypower} of the power form \eqref{eq:intro-power-form} at $\beta=\alpha(r)$. This strictness led Rioul to suggest that $C(r,k)$ in \eqref{eq:intro-coefficient-form} could be increased. For $0<r<1$ and full-dimensional log-concave inputs, nonattainment in the power form \eqref{eq:intro-power-form} at $\beta=\alpha(r)$ and in the coefficient form \eqref{eq:intro-coefficient-form} at $C=C(r,k)$ follows from the reverse Young equality conditions and the log-concave entropy comparison used by Marsiglietti and Melbourne~\cite{marsiglietti2019entropy}. For completeness, we also include these nonattainment arguments in the paper. The problem of identifying pairs of independent inputs that attain equality in sharp R\'enyi EPIs for $0<r<1$ or $1<r<\infty$ also appears in Madiman's Oberwolfach report~\cite[p.~702]{madiman2022problems}.

\subsection{Organization}\label{sec:organization}

Section~\ref{sec:main-results} presents our main results on the sharp dimension-uniform exponent in \eqref{eq:intro-power-form} and coefficient in \eqref{eq:intro-coefficient-form}.
In this section, we also consider the case of fixed dimension, inputs with equal entropy powers, uniform inputs on compact sets of equal volume, and the endpoint orders $r=0,1,\infty$.
Section~\ref{sec:above} develops the uniform-ball estimates, proves the results for $1<r<\infty$, and establishes the sharp exponent in Corollary~\ref{cor:uniform-sharp} for $0<r<1$. Section~\ref{sec:below} proves the log-concave results for $0<r<1$ using radial exponential inputs. Section~\ref{sec:conclusion} concludes the paper. The geometric and integral estimates needed are proved in Appendices~\ref{app:ball} and~\ref{app:exp}.

\section{Main results}\label{sec:main-results}

We first introduce the notation and conventions needed to state our main results.

For $r\in(0,1)\cup(1,\infty)$, an admissible $k$-tuple consists of
independent random vectors $X_1,\ldots,X_k$ with Lebesgue densities and
positive, finite order-$r$ entropy powers.
For a fixed R\'enyi order $r>1$, a fixed dimension $n\ge1$, and a fixed number of summands $k\ge2$,
define the optimal exponent and coefficient by
\begin{align}
 \alpha_{*,n}(r,k)
 &=\inf\bigl\{\beta>0:\ \eqref{eq:intro-power-form}
       \text{ holds for every admissible }k\text{-tuple in }\mathbb R^n\bigr\},
       \label{eq:fixed-dimension-exponent}\\
 c_{*,n}(r,k)
 &=\sup\bigl\{C>0:\ \eqref{eq:intro-coefficient-form}
       \text{ holds for every admissible }k\text{-tuple in }\mathbb R^n\bigr\}.
       \label{eq:fixed-dimension-coefficient}
\end{align}
For i.i.d.\ inputs in the same dimension, define
\begin{equation}\label{eq:iid-fixed-coefficient}
 c^{\mathrm{iid}}_{*,n}(r,k)
 =\sup\left\{C>0:\ 
 \begin{array}{@{}l@{}}
 N_r(X_1+\cdots+X_k)\ge CkN_r(X_1)\\
 \text{for all admissible i.i.d. }X_1,\ldots,X_k\in\mathbb R^n
 \end{array}\right\}.
\end{equation}
For $0<r<1$, define $\alpha_{*,n}(r,k)$, $c_{*,n}(r,k)$, and
$c^{\mathrm{iid}}_{*,n}(r,k)$ by the same formulas
\eqref{eq:fixed-dimension-exponent}--\eqref{eq:iid-fixed-coefficient},
with the additional requirement that each input have a full-dimensional
log-concave density $f$. Thus $\log f$ is concave on the convex set
$\{f>0\}$ and is extended by $-\infty$ outside it.
In either R\'enyi order range, $c_{*,n}(r,k)\le c^{\mathrm{iid}}_{*,n}(r,k)$.

Increasing the exponent $\beta$ preserves \eqref{eq:intro-power-form},
and decreasing the coefficient $C>0$ preserves \eqref{eq:intro-coefficient-form}.
Thus, for fixed $k$, the optimal exponent in \eqref{eq:intro-power-form}
and the optimal coefficient in \eqref{eq:intro-coefficient-form} valid in every dimension are
\begin{align}
 \alpha_*(r,k)&=\sup_{n\ge1}\alpha_{*,n}(r,k),
 \label{eq:optimal-exponent-definition}\\
 c_*(r,k)&=\inf_{n\ge1}c_{*,n}(r,k).
 \label{eq:optimal-coefficient-definition}
\end{align}
If \eqref{eq:intro-power-form} and \eqref{eq:intro-coefficient-form} must hold in every dimension and for every finite $k\ge2$, the optimal exponent and coefficient are
\begin{align}
 \alpha_*(r)&=\sup_{k\ge2}\alpha_*(r,k),
 \label{eq:all-count-exponent}\\
 c_*(r)&=\inf_{k\ge2}c_*(r,k).
 \label{eq:all-count-coefficient}
\end{align}
Starred symbols denote optimization values. The unstarred exponent $\alpha(r)$,
defined in \eqref{eq:intro-known-exponents}, is sufficient in \eqref{eq:intro-power-form}.
For \eqref{eq:intro-coefficient-form}, $C(r,k)$, defined in \eqref{eq:intro-fixed-count-coefficient},
is sufficient for each fixed $k\ge2$, and $C(r)$, defined in \eqref{eq:intro-all-count-coefficient},
is sufficient for all finite $k\ge2$.

We present our results on the R\'enyi EPIs \eqref{eq:intro-power-form} and \eqref{eq:intro-coefficient-form} in four parts. We first treat the order ranges $1<r<\infty$ and $0<r<1$ separately, then consider restricted input classes, and finally treat the endpoint orders $r=0,1,\infty$.

\subsection{R\'enyi orders \texorpdfstring{$r>1$}{r > 1}}\label{sec:main-above}

Fix $1<r<\infty$. The constructions use the uniform density on the Euclidean unit ball. For $n\ge1$, set
\[
 B_n=\{x\in\mathbb R^n:\norm{x}\le1\},\qquad
 \kappa_n=\operatorname{Vol}(B_n),
\]
and define
\begin{equation}\label{eq:ball-input-density}
 f_n^{\mathrm B}(x)=\kappa_n^{-1}\mathbf1_{B_n}(x).
\end{equation}
Let $U_{n,1},U_{n,2},\ldots$ be independent copies with this density.

\begin{theorem}\label{thm:li-sharp}
Fix $1<r<\infty$ and an integer $k\ge2$. The optimal exponent in
\eqref{eq:intro-power-form} is
\begin{equation}\label{eq:li-global-optimum}
 \alpha_*(r,k)=\alpha_*(r)=\alpha(r),
\end{equation}
where $\alpha(r)$ is given by \eqref{eq:intro-known-exponents}.
Moreover, for every admissible $k$-tuple $X_1,\ldots,X_k\in\mathbb R^n$ with $n\ge1$,
\begin{equation}\label{eq:li-strict}
 N_r(X_1+\cdots+X_k)^{\alpha(r)}
 >\sum_{i=1}^k N_r(X_i)^{\alpha(r)}.
\end{equation}
\end{theorem}

Li~\cite{Li2018rényientropypower} proved that $\alpha(r)$ is a sufficient exponent for \eqref{eq:intro-power-form} when $k=2$, meaning that with $\beta=\alpha(r)$, the inequality holds for every admissible pair in every dimension. He also observed that the ratio of $\alpha(r)$ to the lower bound of Bobkov and Marsiglietti~\cite{bobkov2017variants} for the optimal two-input exponent tends to $2$ as $r\to\infty$.
For each fixed $r>1$ and $k\ge2$, Theorem~\ref{thm:li-sharp} establishes the necessity of $\beta\ge\alpha(r)$ for \eqref{eq:intro-power-form} to hold for all admissible $k$-tuples in every dimension. For every $0<\beta<\alpha(r)$, the uniform-ball examples following the proof in Section~\ref{sec:above-proofs} violate \eqref{eq:intro-power-form} in every sufficiently large dimension. Each input in these counterexamples is uniform on a Euclidean ball and hence has a log-concave density. Thus, for every fixed $k\ge2$, $\alpha(r)$ is also the smallest exponent for which \eqref{eq:intro-power-form} holds in every dimension for all independent inputs with log-concave densities.

The equality conditions in Li's two-input proof~\cite{Li2018rényientropypower} and iteration give the strict inequality \eqref{eq:li-strict} in every finite dimension. For each fixed $k\ge2$, the same uniform-ball construction gives inputs for which the ratio of the left-hand side of \eqref{eq:li-strict} to its right-hand side tends to $1$ as $n\to\infty$.

\begin{theorem}
\label{thm:fixed-constant}
Fix $1<r<\infty$ and an integer $k\ge2$. The optimal coefficient in
\eqref{eq:intro-coefficient-form} is
\begin{equation}\label{eq:above-fixed-constant}
 c_*(r,k)=C(r,k),
\end{equation}
where $C(r,k)$ is given by \eqref{eq:intro-fixed-count-coefficient}.
Moreover, for every admissible $k$-tuple $X_1,\ldots,X_k\in\mathbb R^n$ with $n\ge1$,
\begin{equation}\label{eq:above-fixed-linear}
 N_r\left(\sum_{i=1}^k X_i\right)>C(r,k)\sum_{i=1}^k N_r(X_i).
\end{equation}
\end{theorem}

Ram and Sason~\cite{ram2016renyi} proved that $C(r,k)$ is a sufficient coefficient in \eqref{eq:intro-coefficient-form}, meaning that with $C=C(r,k)$ the inequality holds for every admissible $k$-tuple in every dimension.
Note that \eqref{eq:above-fixed-linear} rules out equality in \eqref{eq:intro-coefficient-form} at $C=C(r,k)$ in every finite dimension.

The independent uniform-ball inputs $U_{n,1},\ldots,U_{n,k}$ with common density \eqref{eq:ball-input-density} satisfy
\begin{equation}\label{eq:above-kfold-extremizing}
 \lim_{n\to\infty}
 \frac{N_r\bigl(\sum_{i=1}^k U_{n,i}\bigr)}{k N_r(U_{n,1})}=C(r,k),
\end{equation}
see the proof of Theorem~\ref{thm:fixed-constant} in Section~\ref{sec:above}.
Since the uniform-ball inputs in \eqref{eq:above-kfold-extremizing} have log-concave densities, for $1<r<\infty$, the identity in \eqref{eq:above-fixed-constant} remains valid if each input in the definition of $c_*(r,k)$ is additionally required to have a log-concave density.
Appendix~\ref{app:ball} gives a direct geometric proof of the uniform-ball limit \eqref{eq:above-kfold-extremizing}
using pointwise bounds on the convolution density.
For two summands, the coefficient reduces to
\begin{equation}\label{eq:two-constant}
 C(r,2)=2^{1/\alpha(r)-1}
 =\left(\frac{(r+1)^{r+1}}{2^{r+1}r^r}\right)^{1/(r-1)}.
\end{equation}
\begin{corollary}
\label{cor:fixed-dimension}
Fix $1<r<\infty$ and an integer $k\ge2$.
The optima in \eqref{eq:fixed-dimension-exponent}--\eqref{eq:iid-fixed-coefficient} satisfy
\begin{gather}
 \alpha_{*,n}(r,k)=\alpha_{*,n}(r,2)<\alpha(r)
 \quad(n\ge1),\label{eq:above-fixed-exponent-gap}\\
 C(r,k)<c_{*,n}(r,k)\le c^{\mathrm{iid}}_{*,n}(r,k)\le1
 \quad(n\ge1),\label{eq:above-fixed-coefficient-gap}\\
 \lim_{n\to\infty}\alpha_{*,n}(r,k)=\alpha(r),
 \label{eq:above-fixed-exponent-limit}\\
 \lim_{n\to\infty}c_{*,n}(r,k)
 =\lim_{n\to\infty}c^{\mathrm{iid}}_{*,n}(r,k)=C(r,k).
 \label{eq:above-fixed-coefficient-limits}
\end{gather}
\noeqref{eq:above-fixed-exponent-gap,eq:above-fixed-exponent-limit}
For each $n$, there exist admissible i.i.d.\ random vectors $X_1,\ldots,X_k\in\mathbb R^n$ such that
\[
 N_r(X_1+\cdots+X_k)=c^{\mathrm{iid}}_{*,n}(r,k)\,kN_r(X_1).
\]
\end{corollary}

Suppose that, in the definitions \eqref{eq:fixed-dimension-coefficient} and
\eqref{eq:iid-fixed-coefficient} of the optimal coefficients $c_{*,n}(r,k)$
and $c^{\mathrm{iid}}_{*,n}(r,k)$, respectively,
we additionally require each input $X_i$ to have a log-concave density.
This restriction can only increase the optimal coefficients.
As in the proof of Corollary~\ref{cor:fixed-dimension}, testing
\eqref{eq:intro-coefficient-form} on i.i.d.\ Gaussian inputs gives the upper
bound $1$ for both $c_{*,n}(r,k)$ and $c^{\mathrm{iid}}_{*,n}(r,k)$.
Testing \eqref{eq:intro-coefficient-form} on i.i.d.\ uniform-ball inputs bounds both
$c_{*,n}(r,k)$ and $c^{\mathrm{iid}}_{*,n}(r,k)$ from above by
$N_r(\sum_{i=1}^k U_{n,i})/(kN_r(U_{n,1}))$, which tends to $C(r,k)$
as $n\to\infty$ by \eqref{eq:above-kfold-extremizing}. Both Gaussian and uniform-ball inputs have log-concave densities, so the coefficient
bounds in \eqref{eq:above-fixed-coefficient-gap} and the coefficient limits
in \eqref{eq:above-fixed-coefficient-limits} continue to hold.

We now require a coefficient valid in \eqref{eq:intro-coefficient-form} for every finite summand count $k\ge2$. Bobkov and Chistyakov~\cite{bobkov2015entropypower} proved
\begin{equation}\label{bc:eq:BC}
 N_r(X_1+\cdots+X_k)\ge
 C(r)\sum_{j=1}^kN_r(X_j),\qquad
 C(r)=\frac{r^{1/(r-1)}}e.
\end{equation}
Recall the definition of $c_*(r)$ in \eqref{eq:all-count-coefficient}.

\begin{corollary}\label{bc:thm:main}
For $1<r<\infty$,
\begin{equation}\label{eq:above-all-k-constant}
 c_*(r)=\inf_{k\ge2}C(r,k)=\lim_{k\to\infty}C(r,k)=C(r)=\frac{r^{1/(r-1)}}{e}.
\end{equation}
For every finite $k\ge2$, $C(r,k)>C(r)$, so \eqref{bc:eq:BC} is strict for every admissible $k$-tuple.
For the i.i.d.\ uniform-ball inputs of \eqref{eq:ball-input-density},
\[
 \lim_{k\to\infty}\lim_{n\to\infty}
 \frac{N_r\bigl(\sum_{i=1}^k U_{n,i}\bigr)}{k N_r(U_{n,1})}=C(r).
\]
\end{corollary}

Inequality \eqref{bc:eq:BC} continues to hold with coefficient $C(r)$ when
each $X_i$ is required to have a log-concave density. Let $C$ be any coefficient
for which \eqref{eq:intro-coefficient-form} holds under this restriction in every
dimension and for every finite $k\ge2$. For each fixed $k\ge2$, the uniform-ball
inputs in \eqref{eq:above-kfold-extremizing} have log-concave densities, so testing
\eqref{eq:intro-coefficient-form} on these inputs and letting $n\to\infty$ gives
$C\le C(r,k)$. Taking the infimum over $k\ge2$ and using
\eqref{eq:above-all-k-constant}, we obtain $C\le\inf_{k\ge2}C(r,k)=C(r)$.
Thus $C(r)$ is the largest coefficient for which \eqref{bc:eq:BC} holds uniformly
over all finite $k\ge2$ and all independent log-concave inputs $X_1,\ldots,X_k$.

\subsection{Log-concave inputs at R\'enyi orders \texorpdfstring{$0<r<1$}{0 < r < 1}}\label{sec:main-below}

Fix $0<r<1$. In this range, admissible inputs have full-dimensional
log-concave densities. For two inputs, \eqref{eq:optimal-exponent-definition}
gives $\alpha_*(r,2)=\sup_{n\ge1}\alpha_{*,n}(r,2)$.
Marsiglietti and Melbourne~\cite{marsiglietti2019entropy} showed that
\begin{equation}\label{eq:paper-bounds}
  \max\left\{1,\,
  \frac{(1-r)\log2}
       {2\log\Gamma(1+r)+2r\log(1/r)}\right\}
  \le \alpha_*(r,2)\le\alpha(r).
\end{equation}
Here we use the radial exponential density
\begin{equation}\label{eq:fn}
 f_n^{\mathrm E}(x)=a_n^{\mathrm E}e^{-\sqrt n\,\norm{x}},
\end{equation}
where $a_n^{\mathrm E}>0$ is the normalizing constant and $\norm{x}$ is the Euclidean norm. These densities are full-dimensional and log-concave. Let $X_{n,1}^{\mathrm E},X_{n,2}^{\mathrm E},\ldots$ be independent copies with this density.

\begin{theorem}\label{thm:main}
For $0<r<1$ and every integer $k\ge2$,
\begin{equation}\label{eq:main-result}
 \alpha_*(r,k)=\alpha_*(r)=\alpha(r),
\end{equation}
where $\alpha(r)$ is given by \eqref{eq:intro-known-exponents}.
Moreover, for independent random vectors $X_1,\ldots,X_k\in\mathbb R^n$ with full-dimensional log-concave densities,
\begin{equation}\label{eq:strict-epi}
 N_r(X_1+\cdots+X_k)^{\alpha(r)}
 >\sum_{i=1}^k N_r(X_i)^{\alpha(r)}.
\end{equation}
\end{theorem}

The construction following the proof of Theorem~\ref{thm:main} in Section~\ref{sec:below} starts with i.i.d.\ radial exponential inputs.
For each fixed $k\ge2$ and $0<\beta<\alpha(r)$, this construction yields counterexamples to \eqref{eq:intro-power-form} in every sufficiently large dimension.

The equality conditions in the two-input proof of Marsiglietti and Melbourne~\cite{marsiglietti2019entropy} and iteration give the strict inequality \eqref{eq:strict-epi} in every finite dimension. For each fixed $k\ge2$, the radial exponential inputs can be chosen so that the ratio of the left-hand side of \eqref{eq:strict-epi} to its right-hand side tends to $1$ as $n\to\infty$.

\begin{theorem}
\label{thm:theorem4}
For $0<r<1$ and every integer $k\ge2$,
\begin{equation}\label{eq:optimal-c-result}
 c_*(r,k)=C(r,k),
\end{equation}
where $C(r,k)$ is given by \eqref{eq:intro-fixed-count-coefficient}.
Moreover, for independent random vectors $X_1,\ldots,X_k\in\mathbb R^n$ with full-dimensional log-concave densities,
\begin{equation}\label{eq:below-fixed-linear}
 N_r\left(\sum_{i=1}^k X_i\right)>C(r,k)\sum_{i=1}^k N_r(X_i).
\end{equation}
\end{theorem}

Marsiglietti and Melbourne~\cite{marsiglietti2019entropy} proved \eqref{eq:intro-coefficient-form} with $C=C(r,k)$ for independent inputs with full-dimensional log-concave densities. The strict inequality \eqref{eq:below-fixed-linear} follows from the equality conditions in their proof, as in the proof of \eqref{eq:strict-epi} in Theorem~\ref{thm:main}.

For the i.i.d.\ radial exponential inputs $X_{n,1}^{\mathrm E},\ldots,X_{n,k}^{\mathrm E}$ with density \eqref{eq:fn}, Lemma~\ref{prop:ratio}, proved in Appendix~\ref{app:exp-rate}, gives
\begin{equation}\label{eq:kfold-extremizing}
 \lim_{n\to\infty}
 \frac{N_r\bigl(\sum_{i=1}^k X_{n,i}^{\mathrm E}\bigr)}
      {k N_r(X_{n,1}^{\mathrm E})}=C(r,k).
\end{equation}
The proof of Theorem~\ref{thm:theorem4} in Section~\ref{sec:below} applies \eqref{eq:intro-coefficient-form} to these inputs and uses the limit \eqref{eq:kfold-extremizing} to obtain the upper bound $c_*(r,k)\le C(r,k)$.

\begin{corollary}
\label{cor:below-fixed-dimension}
Fix $0<r<1$ and an integer $k\ge2$.
The optima in \eqref{eq:fixed-dimension-exponent}--\eqref{eq:iid-fixed-coefficient} satisfy
\begin{gather}
 \alpha_{*,n}(r,k)=\alpha_{*,n}(r,2)<\alpha(r),\qquad
 C(r,k)<c_{*,n}(r,k)\le c^{\mathrm{iid}}_{*,n}(r,k)\le1
 \quad(n\ge1),\label{eq:below-fixed-dimension-gap}\\
 \lim_{n\to\infty}\alpha_{*,n}(r,k)=\alpha(r),\qquad
 \lim_{n\to\infty}c_{*,n}(r,k)
 =\lim_{n\to\infty}c^{\mathrm{iid}}_{*,n}(r,k)=C(r,k).
 \label{eq:below-fixed-dimension-limits}
\end{gather}
\noeqref{eq:below-fixed-dimension-gap,eq:below-fixed-dimension-limits}
\end{corollary}

Taking the infimum of $C(r,k)$ over $k\ge2$ gives the following consequence of Theorem~\ref{thm:theorem4}.

\begin{corollary}
\label{thm:below-universal}
For $0<r<1$,
\begin{equation}\label{eq:all-k-constant}
 c_*(r)=\inf_{k\ge2}C(r,k)=\lim_{k\to\infty}C(r,k)=C(r)=e\,r^{1/(1-r)}.
\end{equation}
For every integer $k\ge2$ and independent random vectors $X_1,\ldots,X_k\in\mathbb R^n$ with full-dimensional log-concave densities,
\begin{equation}\label{eq:below-universal-linear}
 N_r\left(\sum_{i=1}^k X_i\right)>c_*(r)\sum_{i=1}^k N_r(X_i).
\end{equation}
For the i.i.d.\ radial exponential inputs of \eqref{eq:fn},
\[
 \lim_{k\to\infty}\lim_{n\to\infty}
 \frac{N_r\bigl(\sum_{i=1}^k X_{n,i}^{\mathrm E}\bigr)}
      {k N_r(X_{n,1}^{\mathrm E})}=C(r).
\]
\end{corollary}

\subsection{Restricted input classes}\label{sec:main-restricted-inputs}\label{sec:main-equal-powers}\label{sec:equal-power-proof}

For the equal-entropy-power problem, fix an integer $k\ge2$. The inputs
$X_1,\ldots,X_k\in\mathbb{R}^n$ are independent, have Lebesgue densities,
and satisfy
\begin{equation}\label{eq:equal-power-condition}
 N_r(X_1)=\cdots=N_r(X_k)\in(0,\infty).
\end{equation}
For $r>1$, define
\begin{equation}\label{eq:equal-power-definition}
 \alpha_{\rm eq}(r,k)=\inf\left\{\beta>0:
 \begin{array}{@{}l@{}}
 \eqref{eq:intro-power-form}\text{ holds for every }n\ge1\text{ and all}\\
 \text{inputs satisfying }\eqref{eq:equal-power-condition}
 \end{array}\right\}.
\end{equation}
For $0<r<1$, define $\alpha_{\rm eq}(r,k)$ by the same formula \eqref{eq:equal-power-definition}, with the additional requirement
that the inputs have full-dimensional log-concave densities.

\begin{corollary}
\label{cor:equal-power-exponent}
For $r\in(0,1)\cup(1,\infty)$ and every integer $k\ge2$,
\begin{equation}\label{eq:equal-power-exponent}
 \alpha_{\rm eq}(r,k)=\frac{\log k}{\log(kC(r,k))},
\end{equation}
with $C(r,k)$ from \eqref{eq:intro-fixed-count-coefficient}. If the inputs in
\eqref{eq:equal-power-definition} are further restricted to be i.i.d.,
\eqref{eq:equal-power-exponent} still holds.
Let $n\ge1$ and let $X_1,\ldots,X_k$ be an admissible $k$-tuple in
$\mathbb R^n$ satisfying \eqref{eq:equal-power-condition}. When $0<r<1$,
assume in addition that each $X_i$ has a full-dimensional log-concave density. Then
\begin{equation}\label{eq:equal-power-strict}
 N_r(X_1+\cdots+X_k)^\beta > kN_r(X_1)^\beta
 \qquad\bigl(\beta\ge\alpha_{\rm eq}(r,k)\bigr).
\end{equation}
Let $T_{n,i}=U_{n,i}$ for $r>1$ as in \eqref{eq:above-kfold-extremizing},
and $T_{n,i}=X_{n,i}^{\mathrm E}$ for $0<r<1$ as in \eqref{eq:kfold-extremizing}.
These inputs satisfy
\[
 \lim_{n\to\infty}
 \frac{N_r(T_{n,1}+\cdots+T_{n,k})^{\alpha_{\rm eq}(r,k)}}
      {kN_r(T_{n,1})^{\alpha_{\rm eq}(r,k)}}=1.
\]
Moreover,
\begin{equation}\label{eq:equal-power-limits}
 \sup_{k\ge2}\alpha_{\rm eq}(r,k)=\alpha_{\rm eq}(r,2)=\alpha(r),\qquad
 \lim_{k\to\infty}\alpha_{\rm eq}(r,k)=1.
\end{equation}
\end{corollary}

\begin{proof}[Proof of Corollary~\ref{cor:equal-power-exponent}]
Write $L=C(r,k)=c_*(r,k)$ in the respective input class.
For the i.i.d.\ inputs $T_{n,i}$ defined above, \eqref{eq:above-kfold-extremizing}
and \eqref{eq:kfold-extremizing} give, in the respective order ranges,
\[
 \frac{N_r(T_{n,1}+\cdots+T_{n,k})}{N_r(T_{n,1})}\longrightarrow kL.
\]
Applying Theorem~\ref{thm:li-sharp} or~\ref{thm:main} to these
inputs yields $kL\ge k^{1/\alpha(r)}>1$. Thus the denominator in
\eqref{eq:equal-power-exponent} is positive.

For inputs $X_i$ with common entropy power $A>0$, the strict coefficient bounds
\eqref{eq:above-fixed-linear} and \eqref{eq:below-fixed-linear} give, in their respective order ranges,
$N_r(X_1+\cdots+X_k)>kLA$. Set $\beta_0=\log k/\log(kL)$.
Since $kL>1$, every $\beta\ge\beta_0$ satisfies $(kL)^\beta\ge(kL)^{\beta_0}=k$. Hence
\[
 N_r(X_1+\cdots+X_k)^\beta>(kL)^\beta A^\beta\ge kA^\beta,
\]
which gives \eqref{eq:equal-power-strict} for every $\beta\ge\beta_0$.
Conversely, the inputs $T_{n,i}$ satisfy
\[
 \frac{N_r(T_{n,1}+\cdots+T_{n,k})^\beta}
      {\sum_{i=1}^kN_r(T_{n,i})^\beta}
 \longrightarrow\frac{(kL)^\beta}{k}.
\]
This limit is less than $1$ for $0<\beta<\beta_0$ and equals
$1$ at $\beta=\beta_0$. Thus $\alpha_{\rm eq}(r,k)=\beta_0$. Substituting $k=2$ and the coefficient
from \eqref{eq:intro-fixed-count-coefficient} into \eqref{eq:equal-power-exponent}
gives $\alpha(r)$ from \eqref{eq:intro-known-exponents}. Since $kL\ge k^{1/\alpha(r)}$,
\eqref{eq:equal-power-exponent} gives $\alpha_{\rm eq}(r,k)\le\alpha(r)$ for every
$k\ge2$, so the supremum is attained at $k=2$. Finally,
\eqref{eq:above-all-k-constant} and \eqref{eq:all-k-constant} give a
positive limit for $L$ as $k\to\infty$, so $\log k/\log(kL)\to1$.
\end{proof}

For two uniform inputs, equality of entropy powers is equivalent to equality of volumes.

\begin{corollary}
\label{cor:uniform-sharp}
For $0<r<1$, set
\begin{equation}\label{eq:uniform-sharp-exponent}
 \alpha_{\mathrm U}(r)
 =\frac{(1-r)\log2}{2\log2+r\log r-(1+r)\log(1+r)}.
\end{equation}
If $X,Y\in\mathbb R^n$ are independent and uniform on compact sets of equal positive volume, then
\begin{equation}\label{eq:uniform-power-form}
 N_r(X+Y)^\beta\ge N_r(X)^\beta+N_r(Y)^\beta
\end{equation}
for every $\beta\ge\alpha_{\mathrm U}(r)$. This range is optimal across all dimensions,
even for Euclidean balls of equal radius.
For the independent unit-ball inputs $U_{n,1},U_{n,2}$ with density \eqref{eq:ball-input-density},
\begin{equation}\label{eq:uniform-sharp-ball-limit}
 \lim_{n\to\infty}
 \frac{N_r(U_{n,1}+U_{n,2})}{N_r(U_{n,1})}
 =2^{1/\alpha_{\mathrm U}(r)}.
\end{equation}
\end{corollary}

Marsiglietti and Melbourne~\cite[Theorems~2--3]{marsiglietti2019entropy}
stated an inequality with the exponent in \eqref{eq:uniform-sharp-exponent}
and gave its geometric formulation. We prove \eqref{eq:uniform-power-form}
for sets of equal volume without assuming convexity. The unit-ball limit
\eqref{eq:uniform-sharp-ball-limit} shows that these inputs violate
\eqref{eq:uniform-power-form} in all sufficiently large dimensions for each
$0<\beta<\alpha_{\mathrm U}(r)$. The exponent satisfies
$\alpha_{\mathrm U}(r)\to1/2$ as $r\downarrow0$ and
$\alpha_{\mathrm U}(r)\to1$ as $r\uparrow1$, whereas the optimal exponent
$\alpha(r)$ for general log-concave inputs diverges as $r\downarrow0$.
Since the sum of two independent uniform inputs need not be uniform,
\eqref{eq:uniform-power-form} cannot be iterated directly to cover three or more summands.

\subsection{Endpoint orders}\label{sec:main-endpoints}\label{sec:below-endpoints}

For each fixed $k\ge2$, we extend definitions \eqref{eq:optimal-exponent-definition}
and \eqref{eq:optimal-coefficient-definition} of the optimal exponent
$\alpha_*(r,k)$ in \eqref{eq:intro-power-form} and the optimal coefficient
$c_*(r,k)$ in \eqref{eq:intro-coefficient-form} to $r=0,1,\infty$.
The independent inputs have full-dimensional log-concave densities at $r=0,1$
and may have any bounded densities at $r=\infty$.

\subsubsection{\texorpdfstring{$r=0$}{r = 0}}\label{sec:order-zero}

Write $K_i=\supp X_i$ and $S=X_1+\cdots+X_k$, so $N_0(X_i)=\Vol(K_i)^{2/n}$.
Suppose first that the closed convex supports $K_i$ all have finite positive volume.
The support of $S$ is the Minkowski sum
$K_1+\cdots+K_k$. Iterating the Brunn--Minkowski
inequality~\cite{gardner2002brunn} gives
\begin{equation}\label{eq:order-zero-brunn-minkowski}
 N_0(S)^{1/2}=\Vol(K_1+\cdots+K_k)^{1/n}
 \ge \sum_{i=1}^k\Vol(K_i)^{1/n}=\sum_{i=1}^k N_0(X_i)^{1/2}.
\end{equation}
Take all $X_i$ uniform on the same unit ball $B_n$. Then $S$ has
support $kB_n$ and $N_0(S)=k^2N_0(X_1)$. For these inputs, the power
form \eqref{eq:intro-power-form} requires $k^{2\beta}\ge k$, hence
$\beta\ge1/2$. This proves
\[
 \alpha_{*,n}(0,k)=\alpha_*(0,k)=\frac12
 \qquad(n\ge1,\ k\ge2).
\]
By the Brunn--Minkowski equality condition, equality holds in \eqref{eq:order-zero-brunn-minkowski}
precisely when all $K_i$ are translates of positive dilates of one
convex body $K$, that is, $K_i=z_i+a_iK$ with $a_i>0$.
If $\Vol(K_i)=\infty$ for some $i$, then $N_0(X_i)=\infty$ and both sides of
\eqref{eq:order-zero-brunn-minkowski} are $+\infty$.

Squaring \eqref{eq:order-zero-brunn-minkowski} gives
$N_0(S)\ge(\sum_i\sqrt{N_0(X_i)})^2\ge\sum_i N_0(X_i)$.
Take $X_1$ uniform on $B_n$
and the remaining inputs uniform on $\varepsilon B_n$. Then
$N_0(S)/\sum_i N_0(X_i)=(1+(k-1)\varepsilon)^2/
[1+(k-1)\varepsilon^2]\to1$ as $\varepsilon\downarrow0$.
Hence $c_{*,n}(0,k)=c_*(0,k)=1$ for every $n\ge1$ and $k\ge2$.

By Theorem~\ref{thm:main}, for $0<r<1$, $\alpha_*(r,k)=\alpha(r)$. As $r\downarrow0$, \eqref{eq:intro-known-exponents} gives
$\alpha(r)\sim\log2/[r\log(1/r)]\to\infty$, while $\alpha_*(0,k)=\frac12$. Thus, $\alpha_*(r,k)$ is discontinuous at $r=0$.
Likewise, \eqref{eq:intro-fixed-count-coefficient} gives $C(r,k)\to1/k$
as $r\downarrow0$, while $c_*(0,k)=1$.

\subsubsection{\texorpdfstring{$r=1$}{r = 1}}\label{sec:order-one}

Iterating the Shannon EPI \eqref{eq:intro-shannon-epi} gives
\eqref{eq:intro-power-form} at $\beta=1$ and \eqref{eq:intro-coefficient-form} at $C=1$.
For i.i.d.\ nondegenerate Gaussian inputs, $N_1(X_1+\cdots+X_k)=kN_1(X_1)$,
so \eqref{eq:intro-power-form} requires $\beta\ge1$ and \eqref{eq:intro-coefficient-form} requires $C\le1$.
Thus,
\[
 \alpha_{*,n}(1,k)=\alpha_*(1,k)=1,\qquad
 c_{*,n}(1,k)=c_*(1,k)=1.
\]
Equality $N_1(X_1+\cdots+X_k)=\sum_{i=1}^k N_1(X_i)$ holds if and only if
$X_1,\ldots,X_k$ are nondegenerate Gaussian vectors with proportional covariance matrices.

\subsubsection{\texorpdfstring{$r=\infty$}{r = ∞}}\label{sec:order-infinity}

For an input $X$ with bounded density $f$, $h_\infty(X)=-\log\lVert f\rVert_\infty$
and $N_\infty(X)=\lVert f\rVert_\infty^{-2/n}$,
where $\lVert f\rVert_\infty$ is the essential supremum of $f$.
For every fixed $k\ge2$, Ram and Sason~\cite[proof of Theorem~1]{ram2016renyi}
give the coefficient-form inequality
\begin{equation}\label{eq:infty-coefficient}
 N_\infty(X_1+\cdots+X_k)
 \ge \left(1-\frac1k\right)^{k-1}\sum_{i=1}^k N_\infty(X_i)
\end{equation}
for independent inputs. For $k=2$, independent uniform vectors on
the same cube attain equality in \eqref{eq:infty-coefficient} in every dimension~\cite{bobkov2014maximum}.

To see the sharpness of \eqref{eq:infty-coefficient} for each fixed $k$, let $S_{n,k}=\sum_{i=1}^k U_{n,i}$
for the independent uniform vectors on the unit ball in
\eqref{eq:ball-input-density}. For every $1<r<\infty$,
entropy power is nonincreasing in its order, and the uniform input
satisfies $N_r(U_{n,1})=N_\infty(U_{n,1})$. Hence
\[
 \left(1-\frac1k\right)^{k-1}
 \le \frac{N_\infty(S_{n,k})}{kN_\infty(U_{n,1})}
 \le \frac{N_r(S_{n,k})}{kN_r(U_{n,1})}.
\]
For fixed $1<r<\infty$, the upper bound tends to $C(r,k)$ as $n\to\infty$
by \eqref{eq:above-kfold-extremizing}. Since $C(r,k)\to(1-1/k)^{k-1}$
as $r\to\infty$ by \eqref{eq:intro-fixed-count-coefficient}, the ball inputs
approach equality in \eqref{eq:infty-coefficient} as $n\to\infty$. Hence
\[
 c_*(\infty,k)=\left(1-\frac1k\right)^{k-1},\qquad
 c_*(\infty)=\inf_{k\ge2}c_*(\infty,k)=\frac1e .
\]
Bobkov and Chistyakov~\cite[Theorem~1]{bobkov2014maximum} proved
\eqref{eq:intro-coefficient-form} at $r=\infty$ with $C=1/e$ for every $n\ge1$ and $k\ge2$.
For each fixed dimension $n$, Madiman, Melbourne, and Xu~\cite[Theorem~1.1]{madiman2017rogozin}
give the optimal coefficient in \eqref{eq:intro-coefficient-form} valid for every $k\ge2$ as
\[
 \inf_{k\ge2}c_{*,n}(\infty,k)=
 \begin{cases}
  \dfrac12, & n=1,\\[4pt]
  \dfrac{\Gamma(1+n/2)^{2/n}}{1+n/2}, & n\ge2.
 \end{cases}
\]

Bobkov and Marsiglietti~\cite{bobkov2017variants}
observed that the power form \eqref{eq:intro-power-form} for $k=2$ fails for every
finite $\beta>0$ when two independent inputs are uniform on the same
interval. For $k\ge2$ and $n\ge1$, consider the following log-concave inputs.
Let $Q=[-1/2,1/2]^n$. Take $X_1$ uniform on $Q$ and
$X_2,\ldots,X_k$ uniform on $\varepsilon Q$, independently, with
$0<\varepsilon<1/(k-1)$. The sum $X_2+\cdots+X_k$ is supported on
$(k-1)\varepsilon Q$. Convolving its law with $\mathbf1_Q$ gives a
density bounded by one and equal to one on $(1-(k-1)\varepsilon)Q$.
Thus $N_\infty(X_1+\cdots+X_k)=N_\infty(X_1)=1$, while
$N_\infty(X_i)=\varepsilon^2$ for $i\ge2$. The power form \eqref{eq:intro-power-form} would require
$1\ge 1+(k-1)\varepsilon^{2\beta}$. With $\inf\varnothing=+\infty$,
this proves $\alpha_{*,n}(\infty,k)=\alpha_*(\infty,k)=+\infty$ for
every $n\ge1$ and $k\ge2$. In particular, $\alpha_*(\infty)=+\infty$.

\section{Uniform-ball estimates and proofs}\label{sec:above}

In Section~\ref{sec:uniform-balls}, we express the entropy power of a sum of
independent uniform-ball inputs in terms of its convolution density.
In Section~\ref{sec:ball-rate}, we show that for each fixed dimension the
optimal exponent in the power form is independent of the number of summands.
We then state a lemma that allows us to determine the limiting ratio of the
entropy power of the sum to that of a single summand as the dimension grows.
Its proof, given in Appendix~\ref{app:ball}, relies on upper and lower bounds
on the convolution density. In Section~\ref{sec:above-proofs}, we prove the
main results in the order stated in Section~\ref{sec:main-above} and then
prove Corollary~\ref{cor:uniform-sharp}.

\subsection{Preliminaries and the uniform-ball family}
\label{sec:uniform-balls}

Recall the uniform-ball density $f_n^{\mathrm B}$ in
\eqref{eq:ball-input-density}. For $n\geq2$, the volume of its support is
\[
 \kappa_n=\frac{\pi^{n/2}}{\Gamma(n/2+1)}.
\]
Recall that $U_{n,1},U_{n,2}$ are independent with common density $f_n^{\mathrm B}$. The entropy of a uniform law is the logarithm of its support volume, giving
\begin{equation}
 h_r(U_{n,1})=h_r(U_{n,2})=\log \kappa_n,
 \qquad N_r(U_{n,1})=N_r(U_{n,2})=\kappa_n^{2/n}.
 \label{eq:uniform-ball-entropy}
\end{equation}
The two-input convolution density is the intersection volume of two
unit balls divided by $\kappa_n^2$:
\[
 {g_n^{\mathrm B}}(z)=(f_n^{\mathrm B}*f_n^{\mathrm B})(z)
 =\frac{\operatorname{vol}(B_n\cap(z+B_n))}{\kappa_n^2}.
\]
The density vanishes outside $2B_n$. It is bounded and compactly supported, so this pair is admissible.

For $k\ge2$, let ${g_{n,k}^{\mathrm B}}=\bigl(f_n^{\mathrm B}\bigr)^{*k}$ be the density
of $U_{n,1}+\cdots+U_{n,k}$. In particular, ${g_{n,2}^{\mathrm B}}={g_n^{\mathrm B}}$.

The density ${g_{n,k}^{\mathrm B}}$ is radial and supported on $kB_n$.
For $r>0$, put $e_1=(1,0,\ldots,0)$ and define
\begin{equation}\label{eq:ball-k-J}
 {I_{n,k}^{\mathrm B}}:=\kappa_n^{r-1}\int_{\mathbb{R}^n}{g_{n,k}^{\mathrm B}}(z)^r\,dz
 =n\int_0^k\rho^{n-1}\bigl(\kappa_n{g_{n,k}^{\mathrm B}}(\rho e_1)\bigr)^r\,d\rho.
\end{equation}
The second equality follows by polar integration, since the unit
sphere has surface area $n\kappa_n$. For $r\ne1$, the definition of
R\'enyi entropy gives
\[
 h_r(U_{n,1}+\cdots+U_{n,k})
 =\log\kappa_n-\frac{\log I_{n,k}^{\mathrm B}}{r-1}.
\]
Since each input has entropy power $\kappa_n^{2/n}$, applying
\eqref{eq:shared-definition} gives
\begin{equation}\label{eq:ball-k-ratio}
 \frac{N_r(U_{n,1}+\cdots+U_{n,k})}{kN_r(U_{n,1})}
 =\frac1k \bigl(I_{n,k}^{\mathrm B}\bigr)^{-2/[n(r-1)]}.
\end{equation}
For two inputs, write
\begin{equation}\label{eq:ball-ratio}
 R_n^{\mathrm B}:=\frac{N_r(U_{n,1}+U_{n,2})}{N_r(U_{n,1})}
 =\bigl(I_{n,2}^{\mathrm B}\bigr)^{-2/[n(r-1)]}.
\end{equation}
Its denominator is a single input entropy power, so the ratio in
\eqref{eq:ball-k-ratio} equals $R_n^{\mathrm B}/2$ when $k=2$.

\subsection{Auxiliary lemmas}
\label{sec:ball-rate}

For a nonnegative function $f$ and $t>0$, write
\[
 \|f\|_t=\left(\int_{\mathbb{R}^n}f(x)^t\,dx\right)^{1/t}.
\]
For $t\ne1$, the conjugate exponent is $t'=t/(t-1)$.

\begin{lemma}\label{lem:count-independence}
For $r\in(0,1)\cup(1,\infty)$ and integers $n\ge1$ and $k\ge2$,
\[
 \alpha_{*,n}(r,k)=\alpha_{*,n}(r,2).
\]
\end{lemma}

\begin{proof}
Fix $\beta>0$. We show that \eqref{eq:intro-power-form} holds at exponent $\beta$
for every admissible pair in $\mathbb R^n$ if and only if it holds for every
admissible $k$-tuple in $\mathbb R^n$.
The admissible input classes in \eqref{eq:fixed-dimension-exponent}
are closed under convolution and positive dilation.
For $r>1$, Young's inequality gives
$\|f*g\|_r\le\|f\|_r\|g\|_1=\|f\|_r$, so every partial sum has
positive, finite entropy power. For $0<r<1$, convolution preserves
full-dimensional log-concavity; an integrable full-dimensional
log-concave density is bounded and has an exponential upper bound,
which gives positive, finite entropy powers at every positive order.
Writing $S_j=X_1+\cdots+X_j$, the binary inequality can therefore
be iterated:
\begin{equation}\label{eq:power-induction}
 N_r(S_k)^\beta
 \ge N_r(S_{k-1})^\beta+N_r(X_k)^\beta
 \ge\cdots\ge\sum_{i=1}^kN_r(X_i)^\beta.
\end{equation}
This proves the forward implication.

For the reverse implication it suffices to consider $k>2$.
Fix an admissible independent pair $X,Y$, and let
$U_{n,3},\ldots,U_{n,k}$ be independent uniform vectors on $B_n$, independent
also of $X,Y$. For every $\varepsilon>0$, the tuple
$X,Y,\varepsilon U_{n,3},\ldots,\varepsilon U_{n,k}$ belongs to the same
admissible class, and
$N_r(\varepsilon U_{n,j})=\varepsilon^2\kappa_n^{2/n}$.
Let $h$ be the density of $X+Y$ and $\mu_\varepsilon$ the law of
$\varepsilon(U_{n,3}+\cdots+U_{n,k})$, supported on
$(k-2)\varepsilon B_n$.
If $r>1$, translation continuity in $L^r$ gives
\[
 \|h*\mu_\varepsilon-h\|_r
 \le\int\|h(\,\cdot-y)-h\|_r\,d\mu_\varepsilon(y)
 \longrightarrow0.
\]
Thus $\int(h*\mu_\varepsilon)^r\to\int h^r$.
If $0<r<1$, the input densities belong to $L^1\cap L^\infty$, so
$h$ is continuous by translation continuity in $L^1$.
It is also log-concave, and satisfies
$h(x)\le A e^{-a\norm{x}}$ for suitable $A,a>0$.
Consequently $h*\mu_\varepsilon\to h$ pointwise, and for
$0<\varepsilon\le1$,
\[
 (h*\mu_\varepsilon)(x)^r
 \le A^r e^{ar(k-2)}e^{-ar\norm{x}}.
\]
Dominated convergence again gives convergence of the $r$-power
integrals. In both cases their limits are positive and finite, hence
\[
 N_r\!\left(X+Y+\varepsilon\sum_{j=3}^kU_{n,j}\right)
 \longrightarrow N_r(X+Y).
\]
Thus the ratio of the two sides of \eqref{eq:intro-power-form} satisfies
\[
 \frac{N_r\!\left(X+Y+\varepsilon\sum_{j=3}^k U_{n,j}\right)^\beta}
      {N_r(X)^\beta+N_r(Y)^\beta+(k-2)\varepsilon^{2\beta}\kappa_n^{2\beta/n}}
 \xrightarrow[\varepsilon\downarrow0]{}
 \frac{N_r(X+Y)^\beta}{N_r(X)^\beta+N_r(Y)^\beta}.
\]
If the $k$-input inequality holds, the limit is at least $1$, giving the binary
inequality. If the limit is less than $1$, so is the $k$-input ratio for all
sufficiently small $\varepsilon>0$.
The valid exponent sets therefore coincide, so their infima agree
without any assumption that the infimum is attained.
\end{proof}

Define
\begin{equation}\label{eq:above-denominator}
 D_+(r)=(r+1)\log(r+1)-r\log r-2\log2.
\end{equation}
Since $D_+(1)=0$ and $D_+'(r)=\log((r+1)/r)>0$, $D_+(r)$ is positive for $r>1$.
\begin{lemma}\label{lem:ball-k-rate}\label{lem:ball-rate}
Fix $r>0$ and an integer $k\ge2$, and put $A=1+r(k-1)$. Then
\begin{equation}\label{eq:ball-k-rate}
 \lim_{n\to\infty}\frac{\log {I_{n,k}^{\mathrm B}}}n
 =\ell_{r,k}
 :=\frac{[2+r(k-2)]\log k+r(k-1)\log r-A\log A}{2}.
\end{equation}
\end{lemma}

For $r\ne1$,
\eqref{eq:ball-k-ratio} gives the limit
$k^{-1}\exp(2\ell_{r,k}/(1-r))$. When $r>1$, this is $C(r,k)$,
because
\begin{align*}
 -\frac{2\ell_{r,k}}{r-1}-\log k
 &=\frac{A\log(A/k)-r(k-1)\log r}{r-1}\\
 &=\log\!\left[r^{1/(r-1)}
       \left(1-\frac1{kr'}\right)^{kr'-1}\right],
\end{align*}
since $kr'-1=A/(r-1)$.
Setting $k=2$ in \eqref{eq:ball-k-rate} gives
\begin{equation}
 \lim_{n\to\infty}\frac{\log {I_{n,2}^{\mathrm B}}}{n}
 =q(r):=\log2+\frac r2\log r-\frac{r+1}2\log(r+1)
 =-\frac{D_+(r)}2.
 \label{eq:Jn-rate}
\end{equation}
The proof of Lemma~\ref{lem:ball-k-rate} is given in Appendix~\ref{app:ball}.
For fixed $r>1$ and $k\ge2$, the limit \eqref{eq:ball-k-rate} in Lemma~\ref{lem:ball-k-rate}
also follows from Carbery's ball-testing principle~\cite{carbery2004multilinear}
and symmetric rearrangement~\cite{wang2014rearrangements}.

\subsection{Proofs of the main results}
\label{sec:above-proofs}
\label{sec:li-sharpness-proof}
\label{sec:li-equality}
\label{sec:fixed-count-above}
\label{sec:coefficient-form}

The proofs of the strict inequalities \eqref{eq:li-strict} and
\eqref{eq:above-fixed-linear} use the equality conditions in the sharp
Young inequality and in $L^1$--$L^r$ interpolation. For a probability density
$f\in L^r$ and $1<p<r$, set $d\mu=f(x)\,dx$ and
$\theta=(p-1)/(r-1)\in(0,1)$. The interpolation inequality
$\|f\|_p\le\|f\|_r^{r'/p'}$ follows from Jensen's inequality,
\begin{equation}\label{eq:interpolation-jensen}
 \int f^p\,dx
 =\mathbb E_\mu[(f^{r-1})^\theta]
 \le\bigl(\mathbb E_\mu[f^{r-1}]\bigr)^\theta
 =\left(\int f^r\,dx\right)^\theta.
\end{equation}
By strict concavity of $z^\theta$, equality requires $f$ to be constant
almost everywhere on $\{f>0\}$, hence uniform on a set of finite positive
Lebesgue measure. Equality in the sharp Young inequality with all exponents
strictly between $1$ and $\infty$ requires Gaussian input densities with
compatible positive definite covariance matrices~\cite{christ2019near}.
Ram and Sason~\cite[Remark~2 and Appendix~A]{ram2016renyi} and
Rioul~\cite[Remark~5]{rioul2018renyi} observed that these conditions are
incompatible, ruling out equality in \eqref{eq:intro-coefficient-form} at $C=C(r,k)$.

\begin{proof}[Proof of Theorem~\ref{thm:li-sharp}]
We first prove that for each $k\ge2$, $\alpha(r)$ is the smallest exponent
for which \eqref{eq:intro-power-form} holds in every dimension.
For $k=2$, the identity \eqref{eq:ball-ratio} and the limit \eqref{eq:Jn-rate} give
\begin{equation}
 \lim_{n\to\infty}R_n^{\mathrm B}
 =\exp\!\left(\frac{D_+(r)}{r-1}\right)
 =\left(\frac{(r+1)^{r+1}}{4r^r}\right)^{1/(r-1)}
 =2^{1/\alpha(r)}.
 \label{eq:ball-ratio-limit}
\end{equation}
If \eqref{eq:intro-power-form} with $k=2$ holds for some exponent $\beta>0$ in every dimension, the equal input powers in \eqref{eq:uniform-ball-entropy} force $\bigl(R_n^{\mathrm B}\bigr)^\beta\geq2$ for every $n$. Passing to the limit gives $2^{\beta/\alpha(r)}\geq2$, hence $\beta\geq\alpha(r)$. More explicitly, for $0<\beta<\alpha(r)$,
\begin{equation}
 \frac{N_r(U_{n,1}+U_{n,2})^\beta}
      {N_r(U_{n,1})^\beta+N_r(U_{n,2})^\beta}
 =\frac{\bigl(R_n^{\mathrm B}\bigr)^\beta}2\longrightarrow2^{\beta/\alpha(r)-1}<1.
 \label{eq:smaller-exponent-fails}
\end{equation}
This gives a counterexample to every smaller exponent in all sufficiently large finite dimensions.

Conversely, Li's theorem proves \eqref{eq:intro-power-form} with $k=2$ at $\beta=\alpha(r)$. If $\beta\geq\alpha(r)$, put $t=\beta/\alpha(r)\geq1$. The elementary inequality $(a+b)^t\geq a^t+b^t$, for $a,b\geq0$, gives
\[
 N_r(X+Y)^\beta
 \geq\bigl(N_r(X)^{\alpha(r)}+N_r(Y)^{\alpha(r)}\bigr)^t
 \geq N_r(X)^\beta+N_r(Y)^\beta.
\]
This proves the two-input identity $\alpha_*(r,2)=\alpha(r)$.

By \eqref{eq:optimal-exponent-definition} and Lemma~\ref{lem:count-independence},
$\alpha_*(r,k)=\alpha_*(r,2)=\alpha(r)$ for every $k\ge2$.
Taking the supremum over $k\ge2$ and using \eqref{eq:all-count-exponent} gives $\alpha_*(r)=\alpha(r)$.

We next prove nonattainment of equality in \eqref{eq:intro-power-form}
at $\beta=\alpha(r)$, as stated in \eqref{eq:li-strict}.
For $k=2$, write $a=\alpha(r)$, $U=\Nr(X)>0$, $V=\Nr(Y)>0$, and choose
\begin{equation}\label{eq:equality-normalization}
 \lambda=\frac{U^a}{U^a+V^a},\qquad
 p=\frac{r}{r-(r-1)\lambda},\qquad
 q=\frac{r}{r-(r-1)(1-\lambda)}.
\end{equation}
Then $0<\lambda<1$, $1<p,q<r$, and
$r'/p'=\lambda$, $r'/q'=1-\lambda$, so the Young relation holds.
With $A_t=t^{1/(2t)}/(t')^{1/(2t')}$ and
$K=(A_pA_q/A_r)^{-2r'}$, Li's scalar estimate gives
$\log K\ge H(\lambda)/a$, where
$H(\lambda)=-\lambda\log\lambda-(1-\lambda)\log(1-\lambda)$.
Sharp Young, interpolation, and this estimate yield, respectively,
the chain underlying Li's proof~\cite{Li2018rényientropypower}:
\begin{equation}\label{eq:li-equality-chain}
\begin{aligned}
 \Nr(X+Y)
 &\ge K\,N_p(X)^\lambda N_q(Y)^{1-\lambda}
      &&\text{(sharp Young)},\\
 &\ge K\,U^\lambda V^{1-\lambda}
      &&\text{($L^1$--$L^r$ interpolation)},\\
 &\ge (U^a+V^a)^{1/a}
      &&\text{(scalar estimate).}
\end{aligned}
\end{equation}
The last step uses
$U^\lambda V^{1-\lambda}=(U^a+V^a)^{1/a}e^{-H(\lambda)/a}$.
Equality in the sharp Young step requires Gaussian input densities. For these densities,
\eqref{eq:interpolation-jensen} is strict at both $p$ and $q$ since
$1<p,q<r$. This proves
\eqref{eq:li-strict} for $k=2$. For $k>2$, the partial sum
$S_{k-1}=X_1+\cdots+X_{k-1}$ is admissible. Apply the strict pair
inequality to $S_{k-1},X_k$ and then use
\eqref{eq:power-induction} for $S_{k-1}$.
\end{proof}

\noindent\emph{Uniform-ball counterexamples and asymptotic equality.}
For $k=2$, \eqref{eq:smaller-exponent-fails} gives counterexamples for every
$0<\beta<\alpha(r)$. At $\beta=\alpha(r)$, the same inputs satisfy
\begin{equation}
 \frac{N_r(U_{n,1}+U_{n,2})^{\alpha(r)}}
      {N_r(U_{n,1})^{\alpha(r)}+N_r(U_{n,2})^{\alpha(r)}}
 =\frac{\bigl(R_n^{\mathrm B}\bigr)^{\alpha(r)}}2\longrightarrow1.
 \label{eq:li-asymptotic-equality}
\end{equation}
For each fixed $k>2$, take independent copies $U_{n,1},\ldots,U_{n,k}$ of the
uniform law on $B_n$. For $\varepsilon,\beta>0$, set
\begin{equation}\label{eq:power-small-dilations}
\begin{aligned}
 S_{n,\varepsilon}^{\mathrm B}
 &=U_{n,1}+U_{n,2}+\varepsilon\sum_{j=3}^kU_{n,j},\\
 \mathcal P_{n,k}^{\mathrm B}(\varepsilon,\beta)
 &=\frac{N_r(S_{n,\varepsilon}^{\mathrm B})^\beta}
 {N_r(U_{n,1})^\beta[2+(k-2)\varepsilon^{2\beta}]}.
\end{aligned}
\end{equation}
The denominator is the sum of the entropy powers raised to $\beta$ for these $k$
inputs. The continuity established in the proof of Lemma~\ref{lem:count-independence} gives
\begin{equation}\label{eq:power-dilation-limit}
 \lim_{\varepsilon\downarrow0}
 \mathcal P_{n,k}^{\mathrm B}(\varepsilon,\beta)=\frac{\bigl(R_n^{\mathrm B}\bigr)^\beta}{2}.
\end{equation}
For $0<\beta<\alpha(r)$, the right-hand side is less than $1$ in every
sufficiently large dimension by \eqref{eq:smaller-exponent-fails}. In each
such dimension, all sufficiently small $\varepsilon>0$ therefore give
counterexamples to \eqref{eq:intro-power-form}.

At $\beta=\alpha(r)$, \eqref{eq:power-dilation-limit} allows us to
choose $0<\varepsilon_n\le1/n$ so that
\[
 \left|\mathcal P_{n,k}^{\mathrm B}(\varepsilon_n,\alpha(r))
       -\frac{\bigl(R_n^{\mathrm B}\bigr)^{\alpha(r)}}2\right|\le\frac1n.
\]
Thus $\mathcal P_{n,k}^{\mathrm B}(\varepsilon_n,\alpha(r))\to1$ as well.
The inputs are independent uniform-ball dilations: two retain unit
radius and the other $k-2$ shrink. This general-input construction
differs from the identically distributed family for the equal-power
exponent in Corollary~\ref{cor:equal-power-exponent}.
For each finite $n$, these inputs satisfy the strict inequality \eqref{eq:li-strict}.
This nonattainment statement alone does not determine the exact
two-input fixed-dimension optimum $\alpha_{*,n}(r,2)$.

\begin{proof}[Proof of Theorem~\ref{thm:fixed-constant}]
By Theorem~1 of Ram and Sason~\cite{ram2016renyi},
\eqref{eq:intro-coefficient-form} holds with $C=C(r,k)$, so $c_*(r,k)\ge C(r,k)$.
Let $U_{n,1},\ldots,U_{n,k}$ be independent random
vectors uniformly distributed on the unit Euclidean ball $B_n\subset\mathbb R^n$.
Lemma~\ref{lem:ball-k-rate} gives the limit \eqref{eq:above-kfold-extremizing}
for these inputs, so every coefficient larger than $C(r,k)$ fails in all
sufficiently large dimensions. This proves $c_*(r,k)=C(r,k)$.

We next prove the strict inequality \eqref{eq:above-fixed-linear}.
Write $U_i=N_r(X_i)$ and $T=\sum_{i=1}^k U_i$. Set $t_i=U_i/T$ and
$q_i=(1-t_i/r')^{-1}$. Since each $U_i>0$ and $k\ge2$, we have
$0<t_i<1$, $1<q_i<r$, and $\sum_i1/q_i'=1/r'$.
With $A_s$ as in the proof of Theorem~\ref{thm:li-sharp}, set
$K=(A_r^{-1}\prod_i A_{q_i})^{-2r'}$. The proof of
Ram and Sason~\cite[Theorem~1]{ram2016renyi} gives
\[
\begin{aligned}
 N_r(X_1+\cdots+X_k)
 &\ge K\prod_{i=1}^k N_{q_i}(X_i)^{t_i}
 &&\text{(sharp Young inequality)}\\
 &\ge K\prod_{i=1}^k U_i^{t_i}
 &&\text{($L^1$--$L^r$ interpolation)}\\
 &\ge C(r,k)\,T
 &&\text{(scalar estimate).}
\end{aligned}
\]
Equality in the sharp Young step is possible only if the density $f_i$ of $X_i$ is Gaussian for every $i$.
Since every $t_i>0$, equality in the second step requires
$N_{q_i}(X_i)=N_r(X_i)$ for each $i$. By \eqref{eq:interpolation-jensen}
with $p=q_i$, this forces each $f_i$ to be constant almost everywhere on
$\{f_i>0\}$. A nondegenerate Gaussian density cannot satisfy this condition,
so the first two steps cannot both be equalities. This proves \eqref{eq:above-fixed-linear}.
\end{proof}

\begin{remark}
For $k=2$, Li's power-form inequality \eqref{eq:intro-power-form}
at $\beta=\alpha(r)$ gives the coefficient $C(r,2)$ in \eqref{eq:intro-coefficient-form}.
Indeed, $\alpha(r)>1$: the function
$E(r)=(r-1)\log2-D_+(r)$ satisfies $E(1)=0$ and
$E'(r)=\log(2r/(r+1))>0$ for $r>1$. For $P=N_r(X)$ and $Q=N_r(Y)$,
Li's inequality and convexity therefore give
\begin{equation}\label{eq:power-to-linear}
 N_r(X+Y)\ge(P^{\alpha(r)}+Q^{\alpha(r)})^{1/\alpha(r)}
       \ge2^{1/\alpha(r)-1}(P+Q).
\end{equation}
Substituting the expression \eqref{eq:intro-known-exponents} for $\alpha(r)$
into $2^{1/\alpha(r)-1}$ gives \eqref{eq:two-constant}.
\end{remark}

\begin{lemma}
\label{lem:coefficient-gap-preliminaries}
Fix $r\in(0,1)\cup(1,\infty)$ and extend the definition of
$C(r,k)$ in \eqref{eq:intro-fixed-count-coefficient} by $C(r,1)=1$.
Then
\begin{equation}\label{eq:count-coefficient-decrease}
 C(r,m)>C(r,k)\qquad(1\le m<k).
\end{equation}
If $X$ has a density and $Z$ is an independent random vector, whose
law may be singular, then
\begin{equation}\label{eq:noise-entropy-monotonicity}
 N_r(X+Z)\ge N_r(X)
\end{equation}
whenever the entropy powers are positive and finite.
\end{lemma}
\begin{proof}
The expression for $C(r,k)$ also gives $C(r,1)=1$.
For $r>1$, put $t=kr'>1$; the part of $\log C(r,k)$ depending
on $k$ is $(t-1)\log(1-1/t)$, whose derivative is
$\log(1-1/t)+1/t<0$.
For $0<r<1$, put $t=kr/(1-r)>0$; the corresponding part is
$(t+1)\log(1+1/t)$, whose derivative is
$\log(1+1/t)-1/t<0$. This proves
\eqref{eq:count-coefficient-decrease}.
If $f$ is the density of $X$ and $\mu$ is the law of $Z$,
Jensen's inequality and Tonelli's theorem give
\[
 \int(f*\mu)^r\le\int f^r\quad(r>1),\qquad
 \int(f*\mu)^r\ge\int f^r\quad(0<r<1).
\]
Raising these inequalities to the power $2/[n(1-r)]$ proves
\eqref{eq:noise-entropy-monotonicity} in both cases.
\end{proof}

We first relate the two gaps in Corollaries~\ref{cor:fixed-dimension}
and~\ref{cor:below-fixed-dimension}. Fix $n\ge1$ and
$r\in(0,1)\cup(1,\infty)$, with the corresponding input class
in \eqref{eq:fixed-dimension-exponent} and
\eqref{eq:fixed-dimension-coefficient}. We claim that
\begin{equation}\label{eq:binary-gap-implication}
 c_{*,n}(r,2)>C(r,2)
 \quad\Longrightarrow\quad
 \alpha_{*,n}(r,2)<\alpha(r).
\end{equation}
\begin{proof}[Proof of \eqref{eq:binary-gap-implication}]
Write $a=\alpha(r)$ and let $U=N_r(X)$, $V=N_r(Y)$, and $S=N_r(X+Y)$
for an admissible independent pair. For $0<t<1$, set
$H(t)=-t\log t-(1-t)\log(1-t)$. Let $b=1/(r-1)$ for $r>1$ and
$b=r/(1-r)$ for $0<r<1$. With $\phi(u)=u\log u$, put
\[
 G(t)=\phi(b)+\phi(b+1)-\phi(b+t)-\phi(b+1-t).
\]
The weighted Young bound with entropy comparison gives
\begin{equation}\label{eq:binary-weighted-young}
 \log S\ge t\log U+(1-t)\log V+H(t)-G(t).
\end{equation}
Indeed, apply \cite[Eqs.~(74)--(76) and (89)]{rioul2018renyi} with
weights $t,1-t$ to $X/\sqrt t,Y/\sqrt{1-t}$. Rescaling gives $H(t)$,
and substitution of the weights in the Young constant gives $-G(t)$.
For $0<r<1$ this bound uses log-concavity of both densities.

The ratio $G/H$ has a unique maximum at $t=1/2$. To see this, write
$z=t(1-t)$ and compute
\[
 \frac{G''(t)}{H''(t)}=\frac{(2b+1)z}{b(b+1)+z}.
\]
This is strictly increasing on $(0,1/2)$. By symmetry,
$G'(1/2)=H'(1/2)=0$, so $G'(t)/H'(t)$ is the average of $G''/H''$
over $[t,1/2]$ with positive weight $-H''$. It therefore increases
strictly with $t$. Since $G(0)=H(0)=0$ by continuous extension,
$G(t)/H(t)$ is in turn the average of $G'/H'$ over $(0,t)$ with
positive weight $H'$, and is strictly increasing there as well.
Symmetry gives the asserted maximum. Also $G(t)=O(t)$ at zero
whereas $H(t)\sim-t\log t$, so by symmetry $G/H$ tends to zero as
$t\downarrow0$ and as $t\uparrow1$.
Substituting $t=1/2$ in $G$ and using \eqref{eq:intro-known-exponents}
and \eqref{eq:intro-fixed-count-coefficient} gives
\[
 G(1/2)=-\log C(r,2)=(1-1/a)\log 2.
\]

Now choose $C(r,2)<c<c_{*,n}(r,2)$. The coefficient form
\eqref{eq:intro-coefficient-form} gives $S\ge c(U+V)$.
The weighted arithmetic--geometric mean inequality applied to
$U/t$ and $V/(1-t)$ therefore gives a second bound,
\begin{equation}\label{eq:binary-weighted-coefficient}
 \log S\ge t\log U+(1-t)\log V+H(t)+\log c.
\end{equation}
Taking the larger of the lower bounds in \eqref{eq:binary-weighted-young}
and \eqref{eq:binary-weighted-coefficient} gives
\[
 \log S\ge t\log U+(1-t)\log V+H(t)-\min\{G(t),-\log c\}.
\]
Since $c<1$ (test the coefficient on i.i.d.\
Gaussian inputs), the ratio $\min\{G(t),-\log c\}/H(t)$ extends
continuously to $[0,1]$ with value zero at $t=0$ and $t=1$. Away from $t=1/2$ it is
strictly below $1-1/a$ by the unique maximum of $G/H$.
At $t=1/2$ the same strict inequality follows from
$-\log c<-\log C(r,2)=G(1/2)$. Its maximum $m$ on $[0,1]$
thus satisfies $m<1-1/a$.

Take $\beta=1/(1-m)<a$. For all $0<t<1$ the combined bound gives
$\log S\ge t\log U+(1-t)\log V+H(t)/\beta$.
At $t=U^\beta/(U^\beta+V^\beta)$ the right-hand side equals
$\log(U^\beta+V^\beta)/\beta$. Hence $S^\beta\ge U^\beta+V^\beta$
for every admissible pair in dimension $n$, proving
\eqref{eq:binary-gap-implication}.
\end{proof}

\begin{proof}[Proof of Corollary~\ref{cor:fixed-dimension}]
Fix $r>1$ and $k\ge2$. We first compute the limit of $\alpha_{*,n}(r,k)$ as $n\to\infty$.
Lemma~\ref{lem:count-independence} and Li's
theorem give
$\alpha_{*,n}(r,k)=\alpha_{*,n}(r,2)\le\alpha(r)$ for every $n$.
Suppose $\beta>0$ satisfies $N_r(X+Y)^\beta\ge N_r(X)^\beta+N_r(Y)^\beta$
for every admissible pair $X,Y\in\mathbb R^n$. Taking $(X,Y)=(U_{n,1},U_{n,2})$ gives
\begin{equation}\label{eq:ball-test-fixed-exponent}
 (R_n^{\mathrm B})^\beta
 =\frac{N_r(U_{n,1}+U_{n,2})^\beta}{N_r(U_{n,1})^\beta}\ge 2.
\end{equation}
By \eqref{eq:ball-ratio-limit}, $R_n^{\mathrm B}>1$ for all sufficiently
large $n$. Taking logarithms in \eqref{eq:ball-test-fixed-exponent} and
then taking the infimum over all such $\beta$ gives
\[
 \frac{\log2}{\log R_n^{\mathrm B}}
 \le\alpha_{*,n}(r,k)\le\alpha(r)
 \qquad\text{for all sufficiently large }n.
\]
The lower bound converges to $\alpha(r)$ by
\eqref{eq:ball-ratio-limit}, proving the limit
$\lim_{n\to\infty}\alpha_{*,n}(r,k)=\alpha(r)$.

Fix also the dimension $n$. We next prove that $c_{*,n}(r,k)>C(r,k)$.
We adapt the radial compactness argument in the proof of
\cite[Proposition~2.2]{jaye2019convolution} to independent inputs,
allowing the limiting densities to lose mass.
Suppose, to the contrary, that $c_{*,n}(r,k)=C(r,k)$.
A common dilation of each tuple in an infimizing sequence gives
independent inputs $X_{1,j},\ldots,X_{k,j}$ with sum $S_j=\sum_{i=1}^k X_{i,j}$ such that
\[
 \sum_{i=1}^kN_r(X_{i,j})=1,
 \qquad
 N_r(S_j)\longrightarrow C(r,k)\quad\text{as }j\to\infty.
\]
Passing to a subsequence, write $N_r(X_{i,j})\to a_i\ge0$ as $j\to\infty$,
where $\sum_i a_i=1$. Let $I=\{i:a_i>0\}$ and suppose $m=|I|<k$.
Then $\sum_{i\in I}a_i=1$. By \eqref{eq:noise-entropy-monotonicity},
we may discard the inputs outside $I$ to obtain a lower bound.
Applying \eqref{eq:intro-coefficient-form} to the remaining $m$ inputs
(with $C(r,1)=1$) and taking the lower limit gives
\[
 \liminf_{j\to\infty}N_r(S_j)
 \ge C(r,m)\sum_{i\in I}a_i=C(r,m)>C(r,k),
\]
where the strict inequality follows from \eqref{eq:count-coefficient-decrease} for $1\le m<k$.
This bound contradicts $N_r(S_j)\to C(r,k)$.
Hence $a_i>0$ for every $1\le i\le k$.

Put $s=2/[n(r-1)]$. For each $j$, let $X_{i,j}^*$ be independent with densities
$f_{i,j}^*$, the symmetric decreasing rearrangements of the input densities $f_{i,j}$.
Equimeasurability gives
\[
 \int f_{i,j}^*\,dx=\int f_{i,j}\,dx=1,\qquad
 \int (f_{i,j}^*)^r\,dx=\int f_{i,j}^r\,dx\longrightarrow a_i^{-1/s}<\infty
 \quad\text{as }j\to\infty.
\]
Let $f_{S_j}$ and $f_{\widetilde S_j}$ denote the densities of
$S_j=\sum_i X_{i,j}$ and $\widetilde S_j=\sum_i X_{i,j}^*$, respectively.
The rearrangement inequality gives $\|f_{\widetilde S_j}\|_r\ge\|f_{S_j}\|_r$~\cite{wang2014rearrangements}.
Together with \eqref{eq:intro-coefficient-form}, this gives
\[
 C(r,k)=C(r,k)\sum_i N_r(X_{i,j}^*)
 \le N_r(\widetilde S_j)\le N_r(S_j)\longrightarrow C(r,k).
\]
We henceforth write $f_{i,j}$ for the rearranged densities,
$X_{i,j}$ for the corresponding independent inputs, and $S_j=\sum_i X_{i,j}$ for their sum.

Choose $B<\infty$ with $\int f_{i,j}^r\le B$ for all $i,j$.
For $x\ne0$, radial monotonicity gives $f_{i,j}(y)\ge f_{i,j}(x)$ on
$B(0,\norm{x})$, whose volume is $\kappa_n\norm{x}^n$.
Integrating $f_{i,j}(y)^p\ge f_{i,j}(x)^p$ with respect to $y$ over this ball
for $p=1$ and $p=r$, and using $\int f_{i,j}=1$ and $\int f_{i,j}^r\le B$, gives
\begin{equation}\label{eq:radial-density-bound}
 f_{i,j}(x)\le E(x):=
 \min\left\{\frac1{\kappa_n\norm{x}^{n}},
       \left(\frac{B}{\kappa_n\norm{x}^{n}}\right)^{1/r}\right\}.
\end{equation}
A diagonal Helly selection for the radial profiles gives
$f_{i,j}\to f_i$ almost everywhere for every $i$.
For $1<q<r$, the two terms in \eqref{eq:radial-density-bound} give
\[
 E(x)^q\le
 \begin{cases}
 (B/\kappa_n)^{q/r}\norm{x}^{-nq/r}, & 0<\norm{x}\le1,\\
 \kappa_n^{-q}\norm{x}^{-nq}, & \norm{x}>1.
 \end{cases}
\]
These bounds are integrable on their respective regions since $nq/r<n<nq$.
Since $0\le f_{i,j},f_i\le E$ almost everywhere, dominated convergence gives
\[
 \|f_{i,j}-f_i\|_q^q=\int_{\mathbb R^n}|f_{i,j}(x)-f_i(x)|^q\,dx
 \longrightarrow 0\quad\text{as }j\to\infty,\qquad 1\le i\le k.
\]
For the convolutions $g_j=f_{1,j}*\cdots*f_{k,j}$ and $g=f_1*\cdots*f_k$, take
\[
 q=\frac{kr}{(k-1)r+1}\in(1,r),\qquad \frac{k}{q}=k-1+\frac1r.
\]
Replacing $f_{i,j}$ by $f_i$ in order gives
\[
 g_j-g=\sum_{i=1}^k
 f_1*\cdots*f_{i-1}*(f_{i,j}-f_i)*f_{i+1,j}*\cdots*f_{k,j},
\]
with absent factors omitted. In each summand the $k-1$ factors other than
$f_{i,j}-f_i$ are bounded by $E$, so Young's convolution inequality gives
\[
 \|g_j-g\|_r\le \|E\|_q^{k-1}\sum_{i=1}^k\|f_{i,j}-f_i\|_q
 \longrightarrow 0\quad\text{as }j\to\infty.
\]
Since $g_j$ is the density of $S_j$,
\begin{equation}\label{eq:limit-convolution-integral}
 \int g^r\,dx=\lim_{j\to\infty}\|g_j\|_r^r
 =\lim_{j\to\infty}N_r(S_j)^{-1/s}=C(r,k)^{-1/s}>0.
\end{equation}
Consequently no $f_i$ is zero. Fatou's lemma gives
\[
 m_i:=\int f_i\,dx\in(0,1],\qquad
 \int f_i^r\,dx\le a_i^{-1/s}.
\]

Let $Y_1,\ldots,Y_k$ be independent with probability densities
$F_i=f_i/m_i$, and put $M=\prod_i m_i$.
These are admissible inputs, and
\begin{align}
 N_r(Y_i)&=m_i^{rs}\left(\int f_i^r\,dx\right)^{-s}
 \ge m_i^{rs}a_i,\label{eq:normalized-input-power}\\
 \left(\int g^r\,dx\right)^{-s}
 &=M^{-rs}N_r(Y_1+\cdots+Y_k).\label{eq:normalized-sum-power}
\end{align}
Combining \eqref{eq:limit-convolution-integral}, \eqref{eq:normalized-input-power},
and \eqref{eq:normalized-sum-power} with the strict inequality \eqref{eq:above-fixed-linear}
of Theorem~\ref{thm:fixed-constant} for $Y_1,\ldots,Y_k$, we obtain
\[
 \begin{aligned}
 C(r,k)
 &=M^{-rs}N_r(Y_1+\cdots+Y_k)\\
 &>C(r,k)M^{-rs}\sum_{i=1}^kN_r(Y_i)\\
 &\ge C(r,k)\sum_{i=1}^k a_i\prod_{\ell\ne i}m_\ell^{-rs}
 \ge C(r,k),
 \end{aligned}
\]
because $m_\ell\le1$ and $\sum_i a_i=1$.
This contradiction proves $c_{*,n}(r,k)>C(r,k)$.

Since $c_{*,n}(r,2)>C(r,2)$, \eqref{eq:binary-gap-implication} and
Lemma~\ref{lem:count-independence} give
$\alpha_{*,n}(r,k)=\alpha_{*,n}(r,2)<\alpha(r)$.

Finally, we compute the limits of the general and i.i.d.\ coefficients as $n\to\infty$
and show that $c^{\mathrm{iid}}_{*,n}(r,k)$ is attained for each fixed $n$.
Combining $C(r,k)<c_{*,n}(r,k)$ with the upper bound from the independent
uniform-ball inputs gives
\[
 C(r,k)<c_{*,n}(r,k)\le c^{\mathrm{iid}}_{*,n}(r,k)
 \le\frac{N_r(U_{n,1}+\cdots+U_{n,k})}{kN_r(U_{n,1})}.
\]
The right-hand side converges to $C(r,k)$ by
\eqref{eq:above-kfold-extremizing}, so the squeeze theorem proves the
limits for both coefficient optima. Testing the coefficient form
\eqref{eq:intro-coefficient-form} on i.i.d.\ nondegenerate Gaussian inputs
$G_1,\ldots,G_k$ gives $c^{\mathrm{iid}}_{*,n}(r,k)\le1$ for every $n$,
since $N_r(G_1+\cdots+G_k)=kN_r(G_1)$.

For i.i.d.\ inputs with common probability density $f$ on $\mathbb R^n$, the sum has density $f^{*k}$.
Writing $N_r(f)$ for the entropy power of a random vector with density $f$,
\eqref{eq:iid-fixed-coefficient} gives
\[
 c^{\mathrm{iid}}_{*,n}(r,k)=\inf_{f\ \mathrm{admissible}}
 \frac{N_r(f^{*k})}{kN_r(f)}.
\]
This ratio is invariant under a common spatial dilation, so we may
normalize $\int f^r\,dx=1$. Set
\[
 \Lambda_{n,r,k}
 :=\sup\left\{\int_{\mathbb R^n}(f^{*k})^r\,dx:
              f\ge0,\ \int f\,dx=1,\ \int f^r\,dx=1\right\}.
\]
For fixed $n,r,k$, Proposition~2.2 of \cite{jaye2019convolution} gives a density $Q$
attaining the supremum $\Lambda_{n,r,k}$.
Since $-2/[n(r-1)]<0$ and $N_r(Q)=1$, it follows that
\[
 c^{\mathrm{iid}}_{*,n}(r,k)
 =\frac1k\Lambda_{n,r,k}^{-2/[n(r-1)]}
 =\frac{N_r(Q^{*k})}{kN_r(Q)}>C(r,k),
\]
where the strict inequality is Theorem~\ref{thm:fixed-constant}
applied to independent copies with density $Q$.
Thus $f=Q$ maximizes $\int_{\mathbb R^n}(f^{*k})^r\,dx$ among probability densities
with $\int f^r\,dx=1$ and minimizes $N_r(f^{*k})/(kN_r(f))$ over all admissible
common densities $f$. This also proves $c^{\mathrm{iid}}_{*,n}(r,k)>C(r,k)$
directly.
\end{proof}

\begin{proof}[Proof of Corollary~\ref{bc:thm:main}]
For $t=kr'-1>0$, the inequality $\log(1+1/t)<1/t$ gives
\[
 (kr'-1)\log\!\left(1-\frac1{kr'}\right)
 =-t\log(1+1/t)>-1.
\]
As $k\to\infty$, this expression tends to $-1$. Hence
$C(r,k)>C(r)$ for every finite $k$, and $C(r,k)\to C(r)$.
It follows from \eqref{eq:all-count-coefficient} and Theorem~\ref{thm:fixed-constant} that
\[
 c_*(r)=\inf_{k\ge2}c_*(r,k)
 =\inf_{k\ge2}C(r,k)=C(r).
\]
For every finite admissible family, the same theorem gives
\begin{equation}\label{bc:eq:strict}
 N_r(X_1+\cdots+X_k)
 \ge C(r,k)\sum_{i=1}^kN_r(X_i)
 >C(r)\sum_{i=1}^kN_r(X_i),
\end{equation}
proving nonattainment.

To make the asymptotically extremizing family explicit, for each
$k\ge2$ choose $n_k\ge k$ sufficiently large in
\eqref{eq:above-kfold-extremizing} that independent uniform vectors
$U_{n_k,1},\ldots,U_{n_k,k}$ on the unit ball satisfy
\[
 0\le
 \frac{N_r(U_{n_k,1}+\cdots+U_{n_k,k})}{kN_r(U_{n_k,1})}
 -C(r,k)<\frac1k.
\]
These ratios converge to $C(r)$ as $k\to\infty$, with
$n_k\to\infty$. Thus every coefficient larger than $C(r)$ fails
for some finite count and dimension.
\end{proof}

\noindent\emph{Example ($r=2$).}
At order two, the ball limit \eqref{eq:ball-ratio-limit} and the coefficient
formulas \eqref{eq:intro-fixed-count-coefficient} and \eqref{eq:intro-all-count-coefficient} give
\[
 \lim_{n\to\infty}R_n^{\mathrm B}=\frac{27}{16},
 \qquad \alpha(2)=\frac{\log2}{\log(27/16)}\approx1.3247006966,
\]
\[
 C(2,2)=\frac{27}{32},\qquad C(2)=\frac2e.
\]

\begin{remark}
For $r>1$, under the extended convention allowing zero input entropy powers,
convolution with a probability law cannot increase an $L^r$ norm
and hence cannot decrease $N_r$. If the total input entropy power
is positive and finite, discard the zero-power inputs and apply
\eqref{bc:eq:strict} if at least two inputs remain. If $X_j$ is the only
input with positive entropy power, adding the other independent inputs
cannot decrease $N_r(X_j)$ by \eqref{eq:noise-entropy-monotonicity}.
Since $C(r)<1$, we obtain the strict form of \eqref{bc:eq:BC},
\[
 N_r(X_1+\cdots+X_k)\ge N_r(X_j)>C(r)N_r(X_j)
 =C(r)\sum_{i=1}^k N_r(X_i).
\]
Consequently, equality in \eqref{bc:eq:BC} occurs only
when all input powers and the power of their sum are zero.
\end{remark}

\begin{proof}[Proof of Corollary~\ref{cor:uniform-sharp}]
Fix $0<r<1$. Recall from \eqref{eq:above-denominator} that
$D_+(r)=(r+1)\log(r+1)-r\log r-2\log 2$. The denominator in \eqref{eq:uniform-sharp-exponent}
is $-D_+(r)>0$, since $D_+(1)=0$ and $D_+$ is strictly increasing.

Let $V$ be the common volume of the two sets. Then
$N_t(X)=N_t(Y)=V^{2/n}=:P$ for every $t>0$.
Choose $p=q=2r/(1+r)$, so that $r'/p'=r'/q'=1/2$.
The sharp reverse Young inequality~\cite{brascamp1976best} gives
\[
\begin{aligned}
 N_r(X+Y)
 &\ge 2\exp\!\left\{r'\left(\frac{\log r}{r}-\frac{2\log p}{p}\right)\right\}P\\
 &=\exp\!\left\{\frac{2\log2+r\log r-(1+r)\log(1+r)}{1-r}\right\}P
 =2^{1/\alpha_{\mathrm U}(r)}P.
\end{aligned}
\]
Thus for every $\beta\ge\alpha_{\mathrm U}(r)$,
$N_r(X+Y)^\beta\ge 2^{\beta/\alpha_{\mathrm U}(r)}P^\beta
\ge 2P^\beta=N_r(X)^\beta+N_r(Y)^\beta$.

For necessity, combining \eqref{eq:ball-ratio} with the limit \eqref{eq:Jn-rate} gives
\[
 \lim_{n\to\infty}\log R_n^{\mathrm B}
 =\frac{2q(r)}{1-r}
 =\frac{\log2}{\alpha_{\mathrm U}(r)},
\]
which proves \eqref{eq:uniform-sharp-ball-limit}. If \eqref{eq:uniform-power-form}
holds in every dimension for some $\beta>0$, applying it to $U_{n,1}$ and
$U_{n,2}$ gives $(R_n^{\mathrm B})^\beta\ge2$. Passing to the limit yields
$2^{\beta/\alpha_{\mathrm U}(r)}\ge2$, hence
$\beta\ge\alpha_{\mathrm U}(r)$. The two unit balls have equal volume, so
this also proves optimality for Euclidean balls of equal radius.
\end{proof}

\section{Proofs for log-concave inputs at R\'enyi orders \texorpdfstring{$0<r<1$}{0 < r < 1}}\label{sec:below}

In Section~\ref{sec:below-radial}, we recall the radial exponential family and
consider a sum of independent random vectors with a common radial exponential
density. In Section~\ref{sec:below-lemmas}, we present the auxiliary lemmas,
beginning with a representation of each summand as the product of a standard
Gaussian random vector and an independent positive random variable.
We prove these lemmas in Appendix~\ref{app:exp}, where we use this
representation to derive the density of the sum and determine the limiting
ratio of the entropy power of the sum to that of a single summand as the
dimension grows. In Section~\ref{sec:below-proofs}, we prove the main results
in the order stated in Section~\ref{sec:main-below}.

\subsection{Preliminaries and the radial exponential family}\label{sec:below-radial}

For each positive integer $n$, recall the independent copies
$X_{n,1}^{\mathrm E},X_{n,2}^{\mathrm E},\ldots$ with density $f_n^{\mathrm E}$ from \eqref{eq:fn}. Its normalization constant is
\[
  a_n^{\mathrm E}=\frac{n^{n/2}\Gamma(n/2)}
             {2\pi^{n/2}\Gamma(n)}.
\]
Here $\norm{x}$ denotes the Euclidean norm; its convexity makes $f_n^{\mathrm E}$ log-concave. Let
$X_n^{\mathrm E}=X_{n,1}^{\mathrm E}$ and $Y_n^{\mathrm E}=X_{n,2}^{\mathrm E}$, and write
$S_{n,k}^{\mathrm E}=X_{n,1}^{\mathrm E}+\cdots+X_{n,k}^{\mathrm E}$ and ${g_{n,k}^{\mathrm E}}=\bigl(f_n^{\mathrm E}\bigr)^{*k}$.
In particular, ${g_n^{\mathrm E}}={g_{n,2}^{\mathrm E}}$ is the density of $X_n^{\mathrm E}+Y_n^{\mathrm E}$.

Writing $\omega_{n-1}=2\pi^{n/2}/\Gamma(n/2)$ for the surface area of the
unit sphere in $\mathbb{R}^n$, polar integration gives
\[
  \int_{\mathbb{R}^n}e^{-\sqrt n\,\norm{x}}\dd x
  =\omega_{n-1}\frac{\Gamma(n)}{n^{n/2}},
\]
which verifies the normalization in \eqref{eq:fn}. Changing variables by
$y=rx$ gives the exact input integral
\begin{equation}\label{eq:input-integral}
  I_{f,n}(r):=\int_{\mathbb{R}^n}f_n^{\mathrm E}(x)^r\dd x
  =\bigl(a_n^{\mathrm E}\bigr)^{\,r-1}r^{-n}.
\end{equation}
By Stirling's formula,
\begin{equation}\label{eq:cn-limit}
  \lim_{n\to\infty}\frac{\log a_n^{\mathrm E}}{n}
  =\frac{1-\log(2\pi)}{2}.
\end{equation}
The input rate is therefore
\begin{equation}\label{eq:Lf}
  L_f(r):=\lim_{n\to\infty}\frac1n\log I_{f,n}(r)
  =\frac{1-r}{2}\log\frac{2\pi}{e}-\log r.
\end{equation}

\subsection{Auxiliary lemmas}\label{sec:below-lemmas}

The Gaussian mixture below expresses the $k$-fold convolution $(f_n^{\mathrm E})^{*k}$
as an integral over a single positive scale. Under the shape--rate convention,
a Gamma random variable $V\sim\GammaDist(a,\lambda)$ with shape $a>0$
and rate $\lambda>0$ has density $\lambda^a v^{a-1}e^{-\lambda v}/\Gamma(a)$
for $v>0$.

\begin{lemma}\label{lem:exp-mixture}
If $Z_n\sim\Normal(0,I_n)$ is independent of
\[
  V_n\sim\GammaDist\!\left(\frac{n+1}{2},\frac n2\right),
\]
then
\begin{equation}\label{eq:mixture}
  X_n^{\mathrm E}\overset{\mathrm d}{=}\sqrt{V_n}\,Z_n.
\end{equation}

For independent copies, the sum $S_{n,k}^{\mathrm E}$ is conditionally Gaussian
with covariance $W_{n,k}I_n$, where
\[
 W_{n,k}\sim\GammaDist\left(\frac{k(n+1)}2,\frac n2\right).
\]
\end{lemma}

The proof of Lemma~\ref{lem:exp-mixture} is given in Appendix~\ref{app:exp-mixture}.

For the two-input specialization, write
$D_-(r)=(1+r)\log(1+r)-r\log(4r)$ for the denominator in
\eqref{eq:intro-known-exponents} when $0<r<1$.
The function $D_-$ extends continuously to $[0,1]$, with $D_-(0)=D_-(1)=0$, and
\[
  D_-''(r)=-\frac{1}{r(1+r)}<0.
\]
Strict concavity gives $D_-(r)>0$ on $(0,1)$.

\begin{lemma}\label{prop:ratio}
Fix $0<r<1$ and an integer $k\ge2$, and set $A=1+(k-1)r$.
For the independent copies from \eqref{eq:fn},
\begin{equation}\label{eq:kfold-power-ratio}
\begin{split}
  \lim_{n\to\infty}\frac{\Nr(S_{n,k}^{\mathrm E})}{k\Nr(X_{n,1}^{\mathrm E})}
  &=\frac1k\exp\left\{
     \frac{A\log A-kr\log k-(k-1)r\log r}{1-r}\right\}\\
  &=r^{1/(1-r)}\left(\frac A{kr}\right)^{A/(1-r)}
   =C(r,k).
\end{split}
\end{equation}

In particular, the case $k=2$ gives
\begin{equation}\label{eq:ratio-limit}
  \lim_{n\to\infty}
  \frac{\Nr(X_n^{\mathrm E}+Y_n^{\mathrm E})}{\Nr(X_n^{\mathrm E})}
  =\exp\!\left(\frac{D_-(r)}{1-r}\right)
  =2^{1/\alpha(r)}.
\end{equation}

\end{lemma}

The proof of Lemma~\ref{prop:ratio} is given in Appendix~\ref{app:exp-rate}.

\begin{lemma}\label{lem:exp-dilation-continuity}
Fix $0<r<1$, $n\ge1$, and $k>2$. Let $X_{n,1}^{\mathrm E},\ldots,X_{n,k}^{\mathrm E}$
be independent copies with density \eqref{eq:fn}, and put
\[
 S_{n,\varepsilon}^{\mathrm E}=X_{n,1}^{\mathrm E}+X_{n,2}^{\mathrm E}
                     +\varepsilon\sum_{j=3}^k X_{n,j}^{\mathrm E}.
\]
Then
\[
 N_r(S_{n,\varepsilon}^{\mathrm E})\longrightarrow
 N_r(X_{n,1}^{\mathrm E}+X_{n,2}^{\mathrm E})\qquad(\varepsilon\downarrow0).
\]
\end{lemma}

The proof of Lemma~\ref{lem:exp-dilation-continuity} is given in Appendix~\ref{app:exp-continuity}.

\subsection{Proofs of the main results}
\label{sec:below-proofs}
\label{sec:below-limit}
\label{sec:equality}
\label{sec:theorem4}
\label{sec:below-universal-proof}

The proofs of the strict inequalities \eqref{eq:strict-epi} and
\eqref{eq:below-fixed-linear} use the equality conditions in the sharp reverse
Young inequality and in the log-concave entropy comparison.

Equality in sharp reverse Young requires Gaussian inputs, both for two
inputs and for its multi-input form
\cite[Theorem~3 and Corollary~2]{rioul2018renyi}. On the other hand, the
log-concave entropy comparison used by Marsiglietti and Melbourne~\cite{marsiglietti2019entropy} is
\begin{equation}\label{eq:entropy-comparison}
  h_r(W)-h_t(W)\le n[\eta(r)-\eta(t)],\qquad
  0<r<t<1,\qquad \eta(t)=\frac{\log t}{t-1}.
\end{equation}
For a Gaussian $G\sim\Normal(m,\Sigma)$ with $\Sigma\succ0$,
\[
  h_t(G)=\frac12\log\bigl((2\pi)^n\det\Sigma\bigr)
                   +\frac n2\eta(t).
\]
Since
\[
  \eta'(t)=\frac{1-1/t-\log t}{(t-1)^2}<0\qquad(0<t<1),
\]
the difference $\eta(r)-\eta(t)$ is positive for $r<t<1$, and hence
\[
  h_r(G)-h_t(G)=\frac n2[\eta(r)-\eta(t)]
                  <n[\eta(r)-\eta(t)].
\]
Thus the Gaussian equality condition in reverse Young is incompatible
with equality in \eqref{eq:entropy-comparison}.

\begin{proof}[Proof of Theorem~\ref{thm:main}]
We first prove that for each $k\ge2$, $\alpha(r)$ is the smallest exponent
for which \eqref{eq:intro-power-form} holds in every dimension for independent
inputs with full-dimensional log-concave densities.
For $k=2$, sufficiency at $\alpha(r)$ is Theorem~1 of
\cite{marsiglietti2019entropy}; every larger exponent follows from
$(u+v)^t\ge u^t+v^t$ for $t\ge1$. For necessity, choose
$0<\beta<\alpha(r)$ and write
$R_n^{\mathrm E}=\Nr(X_n^{\mathrm E}+Y_n^{\mathrm E})/\Nr(X_n^{\mathrm E})$. Lemma~\ref{prop:ratio} gives
\[
 \bigl(R_n^{\mathrm E}\bigr)^\beta\longrightarrow2^{\beta/\alpha(r)}<2.
\]
Since $X_n^{\mathrm E},Y_n^{\mathrm E}$ are identically distributed,
\eqref{eq:intro-power-form} with $k=2$ fails at this $\beta<\alpha(r)$
in every sufficiently large dimension. Hence
$\alpha_*(r,2)=\alpha(r)$.

Fix $k\ge2$. By Lemma~\ref{lem:count-independence},
$\alpha_{*,n}(r,k)=\alpha_{*,n}(r,2)$ for every $n$.
Thus \eqref{eq:optimal-exponent-definition} gives
$\alpha_*(r,k)=\alpha_*(r,2)=\alpha(r)$, and \eqref{eq:all-count-exponent}
gives $\alpha_*(r)=\alpha(r)$.

We next prove nonattainment of equality in \eqref{eq:intro-power-form}
at $\beta=\alpha(r)$, as stated in \eqref{eq:strict-epi}.
For $k=2$, write $a=\alpha(r)$, $U=\Nr(X)>0$, and $V=\Nr(Y)>0$.
Following the proof of \cite[Theorem~1]{marsiglietti2019entropy}, set
\begin{equation}\label{eq:equality-parameters}
  \lambda=\frac{U^a}{U^a+V^a},\qquad
  p=\frac{r}{r+(1-r)\lambda},\qquad
  q=\frac{r}{r+(1-r)(1-\lambda)}.
\end{equation}
Then $0<\lambda<1$, $r<p,q<1$, and
\[
  \frac1{p'}+\frac1{q'}=\frac1{r'},\qquad
  \lambda=\frac{r'}{p'},\qquad 1-\lambda=\frac{r'}{q'}.
\]
Set $B_{r,t}=\exp\{-2[\eta(r)-\eta(t)]\}$, and let $K>0$ be the
sharp reverse Young factor for $X+Y$, obtained by applying
\cite[Theorem~3]{rioul2018renyi} to $X/\sqrt\lambda$ and
$Y/\sqrt{1-\lambda}$. Combining this bound with \eqref{eq:entropy-comparison}
and the scalar estimate of Marsiglietti and Melbourne gives
\begin{equation}\label{eq:equality-chain}
\begin{aligned}
  \Nr(X+Y)
  &\ge K\,N_p(X)^\lambda N_q(Y)^{1-\lambda}
       &&\text{(sharp reverse Young)},\\
  &\ge K\,B_{r,p}^{\lambda}B_{r,q}^{1-\lambda}
             U^\lambda V^{1-\lambda}
       &&\text{(entropy comparison)},\\
  &\ge (U^a+V^a)^{1/a}
       &&\text{(scalar estimate).}
\end{aligned}
\end{equation}
Equality in the first step requires $X,Y$ to be Gaussian.
For these Gaussian inputs, \eqref{eq:entropy-comparison} is strict both for $(W,t)=(X,p)$ and
for $(W,t)=(Y,q)$, so the second step is strict. Thus the first two steps
cannot both be equalities, proving \eqref{eq:strict-epi} for $k=2$.
For $k>2$, the partial sum $S_{k-1}$ remains full-dimensional and
log-concave. Applying the strict pair inequality to $S_{k-1},X_k$
and then using \eqref{eq:power-induction} proves strictness for
every finite $k$.
\end{proof}

\noindent\emph{Asymptotic equality.}
For $k>2$, take independent $X_{n,1}^{\mathrm E},\ldots,X_{n,k}^{\mathrm E}$
with density \eqref{eq:fn} and set $S_{n,\varepsilon}^{\mathrm E}
=X_{n,1}^{\mathrm E}+X_{n,2}^{\mathrm E}+\varepsilon\sum_{i=3}^k X_{n,i}^{\mathrm E}$.
Positive dilation preserves full-dimensional log-concavity. For $\beta>0$,
the ratio of the two sides of \eqref{eq:intro-power-form} for these inputs is
\begin{equation}\label{eq:exp-power-small-dilations}
 \mathcal P_{n,k}^{\mathrm E}(\varepsilon,\beta)
 :=\frac{N_r(S_{n,\varepsilon}^{\mathrm E})^\beta}
 {N_r(X_{n,1}^{\mathrm E})^\beta[2+(k-2)\varepsilon^{2\beta}]},
\end{equation}
since $N_r(\varepsilon Z)=\varepsilon^2N_r(Z)$. For each fixed $n$,
Lemma~\ref{lem:exp-dilation-continuity} gives
\begin{equation}\label{eq:exp-power-dilation-limit}
 \lim_{\varepsilon\downarrow0}
 \mathcal P_{n,k}^{\mathrm E}(\varepsilon,\beta)
 =\frac{(R_n^{\mathrm E})^\beta}{2}.
\end{equation}
For $0<\beta<\alpha(r)$, the right-hand side tends to
$2^{\beta/\alpha(r)-1}<1$ as $n\to\infty$. Thus for every sufficiently large
$n$, these inputs violate \eqref{eq:intro-power-form} for all sufficiently small
$\varepsilon>0$.

At the critical exponent, for two independent copies of the radial exponential law \eqref{eq:fn},
Lemma~\ref{prop:ratio} and Theorem~\ref{thm:main} give
\begin{equation}\label{eq:extremizing-ratio}
  1<\frac{\Nr(X_n^{\mathrm E}+Y_n^{\mathrm E})^{\alpha(r)}}
       {\Nr(X_n^{\mathrm E})^{\alpha(r)}+\Nr(Y_n^{\mathrm E})^{\alpha(r)}}
  =\frac{\bigl(R_n^{\mathrm E}\bigr)^{\alpha(r)}}2
  \longrightarrow 1\qquad(n\to\infty).
\end{equation}
Since $h_t(X_n^{\mathrm E})=-\log a_n^{\mathrm E}+n\eta(t)$ for $0<t<1$, these inputs attain
equality in the entropy comparison \eqref{eq:entropy-comparison},
while the reverse Young step is strict because $f_n^{\mathrm E}$ is not Gaussian.
For each fixed $k>2$, choose $0<\varepsilon_n\le1/n$ using
\eqref{eq:exp-power-dilation-limit} so that
\[
 \left|\mathcal P_{n,k}^{\mathrm E}(\varepsilon_n,\alpha(r))
       -\frac{\bigl(R_n^{\mathrm E}\bigr)^{\alpha(r)}}2\right|\le\frac1n.
\]
Together with \eqref{eq:extremizing-ratio}, this estimate gives
$\mathcal P_{n,k}^{\mathrm E}(\varepsilon_n,\alpha(r))\to1$ as $n\to\infty$.
All inputs are admissible at every finite $n$. For the equal-power exponent,
Corollary~\ref{cor:equal-power-exponent} uses identically distributed
$k$-tuples as the asymptotically extremizing family.

\begin{proof}[Proof of Theorem~\ref{thm:theorem4}]
For each $n$, the optimal dimension-uniform coefficient $c_*(r,k)$ is bounded
above by the ratio in \eqref{eq:kfold-power-ratio} of Lemma~\ref{prop:ratio}. Passing to the limit gives
$c_*(r,k)\le C(r,k)$. The reverse inequality is supplied by
Theorem~4 of \cite{marsiglietti2019entropy}, so $c_*(r,k)=C(r,k)$.

We next prove the strict inequality \eqref{eq:below-fixed-linear}.
Write $U_i=\Nr(X_i)$ and $T=\sum_{i=1}^k U_i$. Following the proof of
\cite[Theorem~4]{marsiglietti2019entropy}, set
\[
 t_i=\frac{U_i}{T},\qquad r_i=\frac{r}{r+(1-r)t_i}.
\]
Then $0<t_i<1$, $\sum_i t_i=1$, $r<r_i<1$, and $r'/r_i'=t_i$.
As in the proof of Theorem~\ref{thm:main}, write
$B_{r,t}=\exp\{-2[\eta(r)-\eta(t)]\}$. Let $K$ be the sharp reverse
Young factor in entropy-power form for the input exponents $r_1,\ldots,r_k$
and output exponent $r$. Combining the sharp reverse Young inequality for $k$ inputs
with the entropy comparison \eqref{eq:entropy-comparison} and the scalar estimate
of Marsiglietti and Melbourne gives
\[
\begin{aligned}
 \Nr(X_1+\cdots+X_k)
 &\ge K\prod_{i=1}^k N_{r_i}(X_i)^{t_i}
 &&\text{(sharp reverse Young inequality)}\\
 &\ge K\prod_{i=1}^k \bigl(B_{r,r_i}U_i\bigr)^{t_i}
 &&\text{(entropy comparison)}\\
 &\ge C(r,k)\,T
 &&\text{(scalar estimate).}
\end{aligned}
\]
Equality in the first step requires all $X_i$ to be Gaussian
\cite[Corollary~2]{rioul2018renyi}. For each such $X_i$,
\eqref{eq:entropy-comparison} is strict at $t=r_i$, since $r<r_i<1$.
Hence $N_{r_i}(X_i)>B_{r,r_i}U_i$ for every $i$. As all $t_i>0$,
the second step is then strict. Thus the first two steps cannot both
be equalities, proving \eqref{eq:below-fixed-linear}.
\end{proof}

\begin{proof}[Proof of Corollary~\ref{cor:below-fixed-dimension}]
Fix $0<r<1$ and $k\ge2$. We first compute the limit of
$\alpha_{*,n}(r,k)$ as $n\to\infty$. Theorem~1 of \cite{marsiglietti2019entropy} and
Lemma~\ref{lem:count-independence} give
$\alpha_{*,n}(r,k)=\alpha_{*,n}(r,2)\le\alpha(r)$ for every $n$.
For the independent radial exponential inputs from \eqref{eq:fn}, write
\[
 R_n^{\mathrm E}
 =\frac{N_r(X_n^{\mathrm E}+Y_n^{\mathrm E})}{N_r(X_n^{\mathrm E})}.
\]
Suppose \eqref{eq:intro-power-form} holds at exponent $\beta>0$ with $k=2$
for every independent pair in $\mathbb R^n$ with full-dimensional log-concave
densities. Applying it to $X_n^{\mathrm E},Y_n^{\mathrm E}$ gives $(R_n^{\mathrm E})^\beta\ge2$.
Lemma~\ref{prop:ratio} gives $R_n^{\mathrm E}\to2^{1/\alpha(r)}>1$,
so $R_n^{\mathrm E}>1$ for every sufficiently large $n$.
Taking the infimum over the valid exponents gives
\[
 \frac{\log2}{\log R_n^{\mathrm E}}
 \le\alpha_{*,n}(r,k)\le\alpha(r)
 \qquad\text{for all sufficiently large }n.
\]
The left-hand side converges to $\alpha(r)$, proving the limit
$\lim_{n\to\infty}\alpha_{*,n}(r,k)=\alpha(r)$.

Fix also the dimension $n$. We next prove that $c_{*,n}(r,k)>C(r,k)$.
Suppose, for a contradiction, that
$c_{*,n}(r,k)=C(r,k)$. Choose a sequence of $k$-tuples
$(X_{1,j},\ldots,X_{k,j})$ of independent random vectors with full-dimensional
log-concave densities such that
\[
 \frac{N_r(X_{1,j}+\cdots+X_{k,j})}{\sum_{i=1}^k N_r(X_{i,j})}
 \longrightarrow C(r,k)\qquad (j\to\infty).
\]
Translations of the individual inputs and a common invertible linear
map preserve this ratio for each $j$. We may therefore assume that
\[
 \mathbb E X_{i,j}=0,\qquad
 \Sigma_{i,j}:=\operatorname{Cov}(X_{i,j}),\qquad
 \sum_{i=1}^k\Sigma_{i,j}=I_n.
\]
In particular, $0\prec\Sigma_{i,j}\preceq I_n$.

By \cite[Theorem~2(a)]{kim2016global}, there are constants $a_n,b_n>0$
such that every centered log-concave density $q$ with covariance $I_n$
satisfies $q(x)\le\exp(-a_n\|x\|_2+b_n)$.
Consequently, these densities have uniformly bounded fourth moments
and uniformly bounded $r$-th power integrals. Applying this estimate
to $\Sigma_{i,j}^{-1/2}X_{i,j}$ gives a uniform fourth-moment bound
for $X_{i,j}$, as well as
\begin{equation}\label{eq:below-covariance-entropy-bound}
 N_r(X_{i,j})\le B_{n,r}(\det\Sigma_{i,j})^{1/n},
\end{equation}
where $B_{n,r}<\infty$ depends only on $n,r$.
Indeed, the latter assertion follows from
$N_r(AY)=|\det A|^{2/n}N_r(Y)$.
Tightness and uniform integrability of second moments now allow us,
after taking a subsequence, to write
\[
 X_{i,j}\Rightarrow X_i,\qquad
 \Sigma_{i,j}\longrightarrow\Sigma_i=\operatorname{Cov}(X_i),
 \qquad \sum_{i=1}^k\Sigma_i=I_n.
\]
We take the limiting vectors $X_i$ to be independent. Then
$S_j:=\sum_iX_{i,j}\Rightarrow S:=\sum_iX_i$.

Each $S_j$ has a centered log-concave density with covariance $I_n$,
so its density has the same exponential envelope. The law of the weak
limit $S$ is dominated by this envelope times Lebesgue measure and
therefore has a density. If $\Sigma_i\succ0$, the envelope
for $\Sigma_{i,j}^{-1/2}X_{i,j}$ likewise gives a common integrable
exponential envelope for the densities of $X_{i,j}$, since their
covariance eigenvalues are then bounded above and away from zero.
Thus $X_i$ also has a Lebesgue density in this case. These limiting
densities are log-concave, and the corresponding densities converge
almost everywhere by \cite[Proposition~2(a)--(b)]{cule2010theoretical}.
The envelopes remain integrable after raising them to the power $r$;
dominated convergence gives
\[
 N_r(S_j)\longrightarrow N_r(S)\in(0,\infty),\qquad
 N_r(X_{i,j})\longrightarrow N_r(X_i)
 \quad\text{if }\Sigma_i\succ0.
\]
If $\Sigma_i$ is singular, \eqref{eq:below-covariance-entropy-bound}
instead gives $N_r(X_{i,j})\to0$.

Set $J=\{i:\Sigma_i\succ0\}$ and $m=|J|$. If $m=0$, the denominator
of the coefficient-form ratio tends to zero while its numerator tends
to $N_r(S)>0$, contradicting the chosen finite limit. Hence $m\ge1$,
and, with $D=\sum_{i\in J}N_r(X_i)>0$, we have
\[
 C(r,k)=\frac{N_r(S)}{D}.
\]
For $m<k$, write $S=U+Z$, where
$U=\sum_{i\in J}X_i$ and $Z=\sum_{i\notin J}X_i$ are independent.
Although $Z$ may be singular, \eqref{eq:noise-entropy-monotonicity}
still gives $N_r(S)\ge N_r(U)$. The $m$-input coefficient bound
(with $C(r,1)=1$ when $m=1$) and
\eqref{eq:count-coefficient-decrease} imply
\[
 \frac{N_r(S)}{D}\ge\frac{N_r(U)}{D}
 \ge C(r,m)>C(r,k),
\]
a contradiction. If $m=k$, all limiting inputs have full-dimensional
log-concave densities, and the strict inequality
\eqref{eq:below-fixed-linear} gives $N_r(S)/D>C(r,k)$ directly.
Both cases are impossible, proving $c_{*,n}(r,k)>C(r,k)$.

Since $c_{*,n}(r,2)>C(r,2)$, \eqref{eq:binary-gap-implication} and
Lemma~\ref{lem:count-independence} give
$\alpha_{*,n}(r,k)=\alpha_{*,n}(r,2)<\alpha(r)$.

Finally, we compute the limits of the general and i.i.d.\ coefficients as
$n\to\infty$. The i.i.d.\ radial exponential inputs are admissible, so the
definition in \eqref{eq:iid-fixed-coefficient} gives the last inequality in the chain
\[
 C(r,k)<c_{*,n}(r,k)\le c^{\mathrm{iid}}_{*,n}(r,k)
 \le\frac{N_r(X_{n,1}^{\mathrm E}+\cdots+X_{n,k}^{\mathrm E})}
          {kN_r(X_{n,1}^{\mathrm E})}.
\]
The right-hand side converges to $C(r,k)$ by
\eqref{eq:kfold-extremizing}, proving the coefficient limit by the
squeeze theorem for both the general and i.i.d.\ coefficient optima.
Let $G_1,\ldots,G_k$ be i.i.d.\ nondegenerate Gaussian random vectors in
$\mathbb R^n$. Their densities are full-dimensional and log-concave.
Since $N_r(G_1+\cdots+G_k)=kN_r(G_1)$, the definition in
\eqref{eq:iid-fixed-coefficient} gives $c^{\mathrm{iid}}_{*,n}(r,k)\le1$ for every $n$.
\end{proof}

\begin{proof}[Proof of Corollary~\ref{thm:below-universal}]
Recall from \eqref{eq:optimal-coefficient-definition} and \eqref{eq:all-count-coefficient}
that $c_*(r,k)$ is the largest coefficient valid in every dimension for $k$ summands
and that $c_*(r)=\inf_{k\ge2}c_*(r,k)$.
With $t=kr/(1-r)$, Theorem~\ref{thm:theorem4} gives
\[
  c_*(r,k)=C(r,k)
  =r^{1/(1-r)}(1+1/t)^{1+t}.
\]
The function $(1+1/t)^{1+t}$ decreases strictly to $e$ as
$t\to\infty$, since the derivative of its logarithm is
$\log(1+1/t)-1/t<0$. Thus $c_*(r,k)>C(r)=e\,r^{1/(1-r)}$ for every
finite $k$, and its infimum over $k$ is the value in
\eqref{eq:all-k-constant}. Combining \eqref{eq:below-fixed-linear} with
$C(r,k)>C(r)$ gives \eqref{eq:below-universal-linear}.

For sharpness, recall that the independent inputs $X_{n,i}^{\mathrm E}$ in
\eqref{eq:kfold-extremizing} have density $f_n^{\mathrm E}$ from \eqref{eq:fn},
and their ratio
$N_r(X_{n,1}^{\mathrm E}+\cdots+X_{n,k}^{\mathrm E})/[kN_r(X_{n,1}^{\mathrm E})]$
converges to $c_*(r,k)$ as $n\to\infty$ for each fixed $k$.
Choose $n_k\ge k$ so that this ratio differs from $c_*(r,k)$
by less than $1/k$. These ratios converge to $c_*(r)$ as
$k\to\infty$, proving both optimality and the stated asymptotic
extremality. Since $n_k$ is chosen separately for each $k$, no
interchange of limits is needed. Thus the lower bound $C(r)$ of
Marsiglietti and Melbourne~\cite{marsiglietti2019entropy}, given in
\eqref{eq:intro-all-count-coefficient}, is the optimal coefficient
in \eqref{eq:intro-coefficient-form} uniformly over $k$.
\end{proof}

\noindent\emph{Example ($r=1/2$).}
\[
  \exp\!\left(\frac{D_-(1/2)}{1-1/2}\right)=\frac{27}{16},
  \qquad
  \alpha(1/2)=\frac{\log2}{\log(27/16)}
             \simeq1.3247006966.
\]
For each $k\ge2$, we have
\[
  c_*(1/2,k)=\frac14\left(1+\frac1k\right)^{k+1},\qquad
  c_*(1/2,2)=\frac{27}{32},\quad
  c_*(1/2,3)=\frac{64}{81}.
\]
In particular, $2c_*(1/2,2)=27/16$, agreeing with the two-summand
entropy-power limit used to prove optimality of $\alpha(1/2)$.
The counterexamples use increasing dimension. They establish sharpness
without requiring equality at a finite $n$.

\Needspace{18\baselineskip}
\section{Conclusion}\label{sec:conclusion}

We study two forms of the R\'enyi entropy power inequality, the power form
\eqref{eq:intro-power-form} and the coefficient form \eqref{eq:intro-coefficient-form}.
For each fixed number $k\ge 2$ of independent summands, we show that $\alpha(r)$
is the smallest exponent for which \eqref{eq:intro-power-form} holds in every
dimension and that $C(r,k)$ is the largest coefficient for which
\eqref{eq:intro-coefficient-form} holds in every dimension. The sharp exponent
$\alpha(r)$ is independent of $k$. Taking the infimum of $C(r,k)$ over $k\ge 2$
gives the sharp coefficient $C(r)$ for which \eqref{eq:intro-coefficient-form}
holds in every dimension and for every $k\ge 2$. These results hold for general
admissible inputs when $1<r<\infty$ and for inputs with full-dimensional
log-concave densities when $0<r<1$. In both ranges, equality cannot occur in
any finite dimension, either in the power form at its sharp exponent or in the
coefficient form at its sharp coefficient.
To establish sharpness, we construct sequences of inputs for which the ratio
of the two sides of each inequality tends to one as the dimension grows.
We use uniform densities on Euclidean balls for $1<r<\infty$ and radial
exponential densities for $0<r<1$.

We also study these inequalities for summands with equal R\'enyi entropy power.
For $0<r<1$, we determine the sharp exponent for two independent summands
uniformly distributed on compact sets of equal volume, including Euclidean
balls of equal radius. We treat the endpoint orders $r=0,1,\infty$ separately.

For a fixed dimension, finding the smallest exponent in the power form and
finding the largest coefficient in the coefficient form are two distinct
optimization problems. Both merit further study.

\appendices
\section{Proof of Lemma~\ref{lem:ball-k-rate}}
\label{app:ball}

Fix $r>0$ and an integer $k\ge2$. We use the uniform-ball density,
volume, and convolution notation of Section~\ref{sec:uniform-balls}.
For each dimension $n\ge1$, write $d=(k-1)n$,
recall $A=1+r(k-1)$, and set
\begin{equation}\label{eq:ball-k-prefactor}
 B_{n,k}=k^{(k-2)n/2}\frac{\kappa_d}{\kappa_n^{k-1}},\qquad
 b_k=\frac{(k-2)\log k-(k-1)\log(k-1)}2.
\end{equation}
As $n\to\infty$, Stirling's formula gives
\begin{equation}\label{eq:ball-k-prefactor-limit}
 \lim_{n\to\infty}\frac{\log B_{n,k}}n=b_k.
\end{equation}

The following lemma provides upper and lower bounds for the
convolution density. For related pointwise estimates for sums of independent
random vectors uniformly distributed on Euclidean balls, see~\cite{melbourne2026uniform}.

\begin{lemma}\label{lem:ball-k-density}
For $0\le\rho<k$,
\begin{equation}\label{eq:ball-k-density-upper}
 \kappa_n{g_{n,k}^{\mathrm B}}(\rho e_1)
 \le B_{n,k}(1-\rho^2/k^2)^{d/2}.
\end{equation}
For every $0<\varepsilon<1$ and every compact interval
$K\subset[0,k)$, there is a constant $M=M(k,\varepsilon,K)$ such that,
for all sufficiently large $n$ and all $\rho\in K$,
\begin{equation}\label{eq:ball-k-density-lower}
 \kappa_n{g_{n,k}^{\mathrm B}}(\rho e_1)
 \ge(1-M/n)B_{n,k}(1-\varepsilon)^{d/2}
       (1-\rho^2/k^2)^{d/2}.
\end{equation}
\end{lemma}

We first use the bounds in Lemma~\ref{lem:ball-k-density} to prove
Lemma~\ref{lem:ball-k-rate}; the proof of
Lemma~\ref{lem:ball-k-density} is given below.

The upper bound in \eqref{eq:ball-k-density-upper} and the change of
variables $u=\rho^2/k^2$ give the beta-integral estimate
\begin{equation}\label{eq:ball-k-beta-upper}
 {I_{n,k}^{\mathrm B}}\le B_{n,k}^r k^n
 \frac{\Gamma(n/2+1)\Gamma(rd/2+1)}
      {\Gamma((n+rd)/2+1)}.
\end{equation}
Stirling's formula and \eqref{eq:ball-k-prefactor-limit} imply
\[
 \limsup_{n\to\infty}\frac{\log {I_{n,k}^{\mathrm B}}}n
 \le rb_k+\log k
 +\frac{r(k-1)}2\log\bigl(r(k-1)\bigr)
 -\frac A2\log A
 =\ell_{r,k},
\]
where the last equality follows from the definition of $b_k$ in
\eqref{eq:ball-k-prefactor} and the identity $A-1=r(k-1)$.

Next we fix $0<a<b<k$ and $0<\varepsilon<1$.
Apply \eqref{eq:ball-k-density-lower} on $K=[a,b]$ and restrict the
integral in \eqref{eq:ball-k-J} to this interval. For all sufficiently
large $n$,
\[
 {I_{n,k}^{\mathrm B}}\ge n(b-a)a^{n-1}(1-M/n)^rB_{n,k}^r
 (1-\varepsilon)^{rd/2}(1-b^2/k^2)^{rd/2}.
\]
Taking logarithms, using \eqref{eq:ball-k-prefactor-limit}, and then
taking the lower limit gives
\[
 \liminf_{n\to\infty}\frac{\log {I_{n,k}^{\mathrm B}}}n
 \ge\log a+rb_k+\frac{r(k-1)}2
       \left[\log(1-\varepsilon)+\log(1-b^2/k^2)\right].
\]
The function
\[
 \rho\longmapsto\log\rho+
 \frac{r(k-1)}2\log(1-\rho^2/k^2)
\]
has its unique maximum at $\rho_*=k/\sqrt A\in(0,k)$.
Let $a\uparrow\rho_*$, $b\downarrow\rho_*$, and then
$\varepsilon\downarrow0$. The lower bound becomes $\ell_{r,k}$,
proving \eqref{eq:ball-k-rate} for every fixed $r>0$. 

This completes the proof of Lemma~\ref{lem:ball-k-rate}. It remains
to establish the density bounds in Lemma~\ref{lem:ball-k-density}.

\begin{proof}[Proof of Lemma~\ref{lem:ball-k-density}]
The linear map $(x_1,\ldots,x_k)\mapsto\sum_i x_i$ has coarea
Jacobian $k^{n/2}$. Consequently,
\begin{equation}\label{eq:ball-k-fiber}
 {g_{n,k}^{\mathrm B}}(z)=\frac{1}{k^{n/2}\kappa_n^k}
 \operatorname{vol}_d
 \left\{(x_1,\ldots,x_k):\sum_i x_i=z,\ |x_i|\le1\right\},
\end{equation}
where the section carries its induced Euclidean volume. Write
$x_i=z/k+v_i$ and let
\[
 H=\left\{(v_1,\ldots,v_k):\sum_i v_i=0\right\}.
\]
This subspace has dimension $d$, and
\[
 \sum_i|x_i|^2=\frac{|z|^2}{k}+\sum_i|v_i|^2.
\]
The section in \eqref{eq:ball-k-fiber} is therefore contained in the
ball in $H$ with radius $\sqrt{k-|z|^2/k}$. Its volume gives
\eqref{eq:ball-k-density-upper}.

For the lower bound, put $z=\rho e_1$ and take a random vector
$W=(W_1,\ldots,W_k)$ uniformly distributed in the ball in $H$ with
radius
\[
 R=\sqrt{(1-\varepsilon)(k-\rho^2/k)}.
\]
The second and fourth moments of a uniform vector in a Euclidean
ball give, with $a_k=(k-1)/k$,
\begin{align*}
 \mathbb E|W_i|^2&=\frac{R^2a_kn}{d+2},&
 \operatorname{Var}(|W_i|^2)
 &=\frac{2R^4a_k^2n(d+2-n)}{(d+2)^2(d+4)},\\
 \mathbb E\langle z,W_i\rangle&=0,&
 \mathbb E\langle z,W_i\rangle^2
 &=\frac{R^2a_k\rho^2}{d+2}.
\end{align*}
Indeed, the coordinate projection from $H$ onto the $i$th block has
$n$ squared singular values equal to $a_k$. Symmetry also makes
$|W_i|^2$ and $\langle z,W_i\rangle$ uncorrelated. It follows that,
uniformly for $\rho\in K$,
\[
 \mathbb E|z/k+W_i|^2
 \le1-\varepsilon(1-\rho^2/k^2),\qquad
 \operatorname{Var}(|z/k+W_i|^2)=O(n^{-1}).
\]
The first bound stays a fixed positive distance below $1$ on $K$.
Chebyshev's inequality and a union bound over the fixed $k$ blocks
therefore show that all constraints $|z/k+W_i|\le1$ hold with
probability at least $1-M/n$. Thus the section contains this fraction
of the smaller ball's volume. Substitution in
\eqref{eq:ball-k-fiber} proves \eqref{eq:ball-k-density-lower}.
\end{proof}

\section{Technical proofs for radial exponential inputs}\label{app:exp}

Throughout this appendix, $f_n^{\mathrm E}$ is the radial exponential density in
\eqref{eq:fn}, ${g_{n,k}^{\mathrm E}}=\bigl(f_n^{\mathrm E}\bigr)^{*k}$, and $S_{n,k}^{\mathrm E}$ is the sum of
$k$ independent copies. The order $r$ and count $k$ are fixed whenever
the dimension tends to infinity.

\subsection{Proof of Lemma~\ref{lem:exp-mixture}}\label{app:exp-mixture}

To verify the representation, condition on $V_n=v$, under which
$\sqrt{V_n}\,Z_n$ has law $\Normal(0,vI_n)$. Integrating this
conditional density against the density of $V_n$ gives the mixture
density of $\sqrt{V_n}\,Z_n$ at $x$:
\begin{equation}\label{eq:mixture-evaluation}
  \frac{(n/2)^{(n+1)/2}}
       {(2\pi)^{n/2}\Gamma((n+1)/2)}
  \int_0^\infty v^{-1/2}
     e^{-nv/2-\norm{x}^2/(2v)}\dd v.
\end{equation}
We use the elementary identity
\begin{equation}\label{eq:integral-identity}
  \int_0^\infty v^{-1/2}e^{-Av-B/v}\dd v
  =\sqrt{\frac{\pi}{A}}\,e^{-2\sqrt{AB}}
  \qquad(A>0,\ B\ge0).
\end{equation}
Substituting $A=n/2$ and $B=\norm{x}^2/2$ into
\eqref{eq:integral-identity} evaluates the integral in
\eqref{eq:mixture-evaluation} as
$\sqrt{2\pi/n}\,e^{-\sqrt n\,\norm{x}}$.
The duplication formula for $\Gamma$,
\[
  \Gamma(n/2)\Gamma((n+1)/2)
  =2^{1-n}\sqrt\pi\,\Gamma(n),
\]
then simplifies the resulting coefficient to
\[
  \frac{(n/2)^{(n+1)/2}}
       {(2\pi)^{n/2}\Gamma((n+1)/2)}\sqrt{\frac{2\pi}{n}}
  =\frac{n^{n/2}\Gamma(n/2)}{2\pi^{n/2}\Gamma(n)}=a_n^{\mathrm E}.
\]
Thus \eqref{eq:mixture-evaluation} equals $f_n^{\mathrm E}(x)$ in
\eqref{eq:fn}, proving \eqref{eq:mixture}.

The identity \eqref{eq:integral-identity} can be checked directly. Put
$v=t^2$ and, for $B>0$, set $u=\sqrt A\,t-\sqrt B/t$.
Then $At^2+B/t^2=u^2+2\sqrt{AB}$ and
\[
  \frac{\dd t}{\dd u}
  =\frac{1}{2\sqrt A}
    \left(1+\frac{u}{\sqrt{u^2+4\sqrt{AB}}}\right).
\]
The second term is odd when integrated against $e^{-u^2}$ on $\mathbb{R}$,
so the Gaussian integral proves the formula. The case $B=0$ follows
directly, or by monotone convergence as $B\downarrow0$.

For independent copies, the scale variables have the same Gamma rate,
so their shapes add. Conditionally on those scales, the independent
Gaussian vectors have covariance matrices whose sum is $W_{n,k}I_n$.
Thus $W_{n,k}$ has the Gamma law stated in the lemma.\qed

\subsection{Proof of Lemma~\ref{prop:ratio}}\label{app:exp-rate}

We first derive the exact convolution formula from the Gaussian mixture
proved in Appendix~\ref{app:exp-mixture}, then state and apply the
required integral estimate. Restoring the normalizing factors gives the limit
in \eqref{eq:kfold-power-ratio}, from which we deduce \eqref{eq:ratio-limit} for two inputs.
By the exact mixture representation \eqref{eq:mixture}, conditionally
on independent scale variables, $S_{n,k}^{\mathrm E}$ is Gaussian with covariance
$W_{n,k}I_n$, where
\[
  W_{n,k}\sim\GammaDist\left(\frac{k(n+1)}2,\frac n2\right).
\]
Therefore, for $s>0$,
\begin{equation}\label{eq:kfold-density}
\begin{split}
  {g_{n,k}^{\mathrm E}}(\sqrt n\,s e_1)&=b_{n,k}{J_{n,k}^{\mathrm E}}(s),\\
  b_{n,k}&=\frac{(n/2)^{k(n+1)/2}}
                {(2\pi)^{n/2}\Gamma(k(n+1)/2)},\\
  {J_{n,k}^{\mathrm E}}(s)&=\int_0^\infty v^{k/2-1}e^{n\psi_k(s,v)}\dd v,\\
  \psi_k(s,v)&=\frac12\left((k-1)\log v-v-\frac{s^2}{v}\right).
\end{split}
\end{equation}
The formula retains the factor $v^{k/2-1}$ in the exact convolution.
Its effect on the exponential rate as $n\to\infty$ is controlled by
the next lemma.

\begin{lemma}\label{lem:kfold-integral}
Fix $r>0$ and an integer $k\ge2$, and put $A=1+(k-1)r$. Then
\begin{equation}\label{eq:kfold-integral-limit}
  \lim_{n\to\infty}\frac1n\log {T_{n,k}^{\mathrm E}}(r)=K_{r,k},
  \qquad {T_{n,k}^{\mathrm E}}(r)=\int_0^\infty s^{n-1}{J_{n,k}^{\mathrm E}}(s)^r\dd s,
\end{equation}
where
\begin{equation}\label{eq:kfold-K}
  K_{r,k}=\frac A2\log\frac Ar-\frac12\log r-\frac{A+1}{2}.
\end{equation}
\end{lemma}

We defer the proof of Lemma~\ref{lem:kfold-integral} to the end of
this subsection and first apply it with $0<r<1$ to complete the
proof of Lemma~\ref{prop:ratio}.

Set $A=1+(k-1)r$ as in Lemma~\ref{lem:kfold-integral}.
Polar integration in \eqref{eq:kfold-density} gives
\[
  I_{g,n,k}(r):=\int_{\mathbb{R}^n}{g_{n,k}^{\mathrm E}}(x)^r\dd x
    =b_{n,k}^r\omega_{n-1}n^{n/2}{T_{n,k}^{\mathrm E}}(r).
\]
Stirling's formula gives
\[
  \lim_{n\to\infty}\frac{\log b_{n,k}}{n}
      =\frac k2(1-\log k)-\frac12\log(2\pi),\qquad
  \lim_{n\to\infty}\frac1n\log(\omega_{n-1}n^{n/2})
      =\frac12\log(2\pi e).
\]
Apply Lemma~\ref{lem:kfold-integral} and subtract the input rate in
\eqref{eq:Lf}. The resulting integral ratio is
\begin{equation}\label{eq:kfold-integral-ratio}
  \lim_{n\to\infty}\frac1n\log
    \frac{I_{g,n,k}(r)}{I_{f,n}(r)}
  =\frac12\bigl[A\log A-kr\log k-(k-1)r\log r\bigr].
\end{equation}

Using the definition of entropy power gives
\[
 \lim_{n\to\infty}\frac{\Nr(S_{n,k}^{\mathrm E})}{k\Nr(X_{n,1}^{\mathrm E})}
 =\frac1k\exp\left\{
 \frac{A\log A-kr\log k-(k-1)r\log r}{1-r}\right\}
 =C(r,k),
\]
which is \eqref{eq:kfold-power-ratio}. For $k=2$, $A=1+r$ and
\[
 A\log A-2r\log2-r\log r=D_-(r).
\]
Consequently the unnormalized two-input ratio tends to
$\exp\{D_-(r)/(1-r)\}=2^{1/\alpha(r)}$, proving
\eqref{eq:ratio-limit}.

This completes the proof of Lemma~\ref{prop:ratio}. We now prove
the integral estimate in Lemma~\ref{lem:kfold-integral}.

\begin{proof}[Proof of Lemma~\ref{lem:kfold-integral}]
Fix $r>0$ and an integer $k\ge2$. We locate the maximum and bound the tails, retaining the weight in
\eqref{eq:kfold-density}. Throughout,
$r$ and $k$ are fixed; the constants and neighborhoods below do not
depend on $n$. Define
\[
  F(s,v)=\log s+r\psi_k(s,v),\qquad
  M(s)=\sup_{v>0}\psi_k(s,v),\qquad H(s)=\log s+rM(s).
\]
For each fixed $s>0$, $\psi_k(s,v)$ tends to $-\infty$ as
$v\downarrow0$ or $v\to\infty$, so the supremum defining $M(s)$ is attained.
For fixed $v>0$, maximizing over $s$ gives $s^2=v/r$ and
\[
  \sup_{s>0}F(s,v)=\frac A2\log v-\frac r2v
                       -\frac12\log r-\frac12.
\]
The maximum occurs at
\[
  v_*=\frac Ar,\qquad s_*=\frac{\sqrt A}{r},\qquad
  \sup_{s,v>0}F(s,v)=\sup_{s>0}H(s)=K_{r,k}.
\]

\emph{Upper bound.} For $n\ge2$,
\begin{align*}
  {J_{n,k}^{\mathrm E}}(s)&=\int_0^\infty v^{k/2-1}e^{n\psi_k(s,v)}\dd v\\
  &\le e^{(n-2)M(s)}
          \int_0^\infty v^{k/2-1}e^{2\psi_k(s,v)}\dd v\\
  &\le e^{(n-2)M(s)}\int_0^\infty v^{3k/2-2}e^{-v}\dd v\\      
  &= \Gamma(3k/2-1)\,e^{(n-2)M(s)},
\end{align*}
where the last inequality follows from the pointwise bound $v^{3k/2-2}e^{-v-s^2/v}\le v^{3k/2-2}e^{-v}$.
For $\gamma=(k-1)/2>0$, write
\[
  \psi_k(s,v)=\left(\gamma\log v-\frac v4\right)
               -\left(\frac v4+\frac{s^2}{2v}\right)
       \le C_k-\frac{s}{\sqrt2},\qquad
  C_k=\gamma[\log(4\gamma)-1].
\]
It follows that
\[
  Q_{r,k}:=\int_0^\infty s e^{2H(s)}\dd s
     \le e^{2rC_k}\int_0^\infty s^3e^{-\sqrt2rs}\dd s<\infty.
\]
For $n\ge4$, the preceding bounds yield
\[
  {T_{n,k}^{\mathrm E}}(r)
   \le\Gamma(3k/2-1)^r\int_0^\infty s e^{(n-2)H(s)}\dd s
   \le\Gamma(3k/2-1)^r Q_{r,k} e^{(n-4)K_{r,k}}.
\]
Thus $\limsup_n n^{-1}\log {T_{n,k}^{\mathrm E}}(r)\le K_{r,k}$.

\emph{Lower bound.} Given $\varepsilon>0$, choose a positive rectangle
$[a,b]\times[c,d]$ around $(s_*,v_*)$ on which
$F(s,v)\ge K_{r,k}-\varepsilon$. With
$w=\int_c^d v^{k/2-1}\dd v>0$, for $s\in[a,b]$ we have
\[
  {J_{n,k}^{\mathrm E}}(s)\ge
     w\exp\left\{\frac n r(K_{r,k}-\varepsilon-\log s)\right\}.
\]
Consequently,
\[
  {T_{n,k}^{\mathrm E}}(r)\ge w^r\log(b/a)
                    e^{n(K_{r,k}-\varepsilon)}.
\]
Letting $n\to\infty$ and then $\varepsilon\downarrow0$ gives the
matching lower bound, completing the proof.
\end{proof}

\subsection{Proof of Lemma~\ref{lem:exp-dilation-continuity}}\label{app:exp-continuity}

Fix $n$ and put $a=\sqrt n/2$. The density ${g_n^{\mathrm E}}=f_n^{\mathrm E}*f_n^{\mathrm E}$ is bounded
and continuous. The triangle inequality gives
\[
 \|y\|+\|x-y\|\ge\frac{\|x\|+\|y\|}{2},
 \qquad {g_n^{\mathrm E}}(x)\le D_n e^{-a\|x\|}
\]
for a finite constant $D_n$. Let $T=\sum_{j=3}^kX_{n,j}^{\mathrm E}$. For
$0<\varepsilon\le1$, radial integration yields
\[
 \mathbb E e^{a\varepsilon\|T\|}
 \le\prod_{j=3}^k\mathbb E e^{a\varepsilon\|X_{n,j}^{\mathrm E}\|}
 =(1-\varepsilon/2)^{-n(k-2)}
 \le2^{n(k-2)}.
\]
Consequently, the density
${g_{n,\varepsilon}^{\mathrm E}}(x)=\mathbb E {g_n^{\mathrm E}}(x-\varepsilon T)$ satisfies
\[
 {g_{n,\varepsilon}^{\mathrm E}}(x)\le
 D_n2^{n(k-2)}e^{-a\|x\|}.
\]
It converges pointwise to ${g_n^{\mathrm E}}(x)$ as $\varepsilon\downarrow0$.
The displayed bound has an integrable $r$th power, so dominated
convergence gives $\int {g_{n,\varepsilon}^{\mathrm E}}^r\to\int \bigl(g_n^{\mathrm E}\bigr)^r$ and hence
$N_r(S_{n,\varepsilon}^{\mathrm E})\to N_r(X_{n,1}^{\mathrm E}+X_{n,2}^{\mathrm E})$.\qed

\section*{Acknowledgment}
\noindent\emph{Generative-AI use disclosure:} ChatGPT 6.2 Astra (OpenAI) provided
the proof methods used in this paper and assisted with manuscript preparation,
including drafting the main text and the proofs.
The authors have independently verified and take
full responsibility for all arguments and mathematical claims in this paper.

The authors thank Jiange Li and Lei Yu for reviewing the first draft and
for their helpful suggestions.


\end{document}